\documentclass[twocolumn]{aastex701}

\usepackage{amsmath}
\usepackage{etoolbox}

\makeatletter
\def\dataset{\def\doi##1{https://doi.org/##1}\@ifnextchar[{\ydataset}{\xdataset}}
\makeatother

\makeatletter
\patchcmd{\thebibliography}{\baselineskip=13pt plus 1pt \fi\fi}{\baselineskip=9.6pt plus 0.5pt \fi\fi}{}{\ClassWarning{main}{reference spacing unchanged}}
\patchcmd{\thebibliography}{\small}{\footnotesize}{}{\ClassWarning{main}{reference size unchanged}}
\makeatother

\newcommand{\Rearth}{R_\oplus}
\newcommand{\Rsun}{R_\odot}
\newcommand{\Msun}{M_\odot}
\newcommand{\Lsun}{L_\odot}
\newcommand{\tic}{TIC~375035131}
\newcommand{\gcc}{g\,cm$^{-3}$}

\shorttitle{TIC 375035131, a 3.96-day planet candidate}
\shortauthors{Mate\'{a}\v{s}}

\begin{document}

\title{A 3.96-Day Transiting Planet Candidate Around the Apparently Young M4 Dwarf TIC 375035131}

\author[0009-0007-4713-3811]{Branislav Mate\'{a}\v{s}}
\affiliation{Independent researcher; student at Masaryk University, Brno, Czech Republic}
\email[show]{mateas.branislav@gmail.com}

\begin{abstract}
We report a transiting planet candidate around \tic, an active, rapidly rotating M4 dwarf at 92\,pc. The star is 1.2\,mag brighter than dwarfs of its colour. Weak sodium absorption suggests youth, undetected lithium mildly favours an age above $\sim$20\,Myr, and its motion is consistent with the 30--45\,Myr Carina complex. In TESS full-frame images of 1673 small stars we find a 0.1\% dip every 3.962\,d. Two-minute data covering 227 transits give a box depth of $1091\pm125$\,ppm (empirical error), and two other reductions of the same observations agree. In retrospective tests at the original ephemeris, the dip recurs in nine later sectors not used in the search, 2.9--4.2 control standard deviations above the control mean, depending on filter and code (1.4--5.0 with refitted timings). A second analysis with new code finds a consistent depth and shape and no sign that a stable spot pattern causes the dip. Centroids and difference images place the source near the target. With the TESS pixel model and equal depths in both bands, resolved Gaia DR4 photometry of two predicted transits disfavours two of the three main neighbours. For a single host, circular orbit and non-grazing transit, the radius is $1.79^{+0.23}_{-0.21}\,\Rearth$ with our adopted stellar radius and about $1.6\,\Rearth$ scaled to 30--45\,Myr model radii. A strongly diluted, unresolved eclipsing binary at twice the period fits almost as well and remains a viable alternative. Imaging and multi-band transits can test it. A weaker 1.261-d dip recurs but depends on the reduction.
\end{abstract}


\section{Introduction} \label{sec:intro}

Planets younger than a few hundred Myr probe the early stages of radius evolution. Photoevaporation and core-powered mass loss \citep{Owen2017,Gupta2019} may help explain the gap observed in the radius distribution of small planets \citep{Fulton2017}. The location of this gap depends on stellar mass \citep{Cloutier2020}. Transiting planets of known young age are therefore useful benchmarks \citep[e.g.,][]{David2016,Mann2016,Newton2019,Plavchan2020,Rizzuto2020}, but examples smaller than about $2\,\Rearth$ remain scarce \citep[e.g.,][]{Hedges2021,Newton2021,Capistrant2024}.

Young stars are active. Their spots modulate the light at the per-cent level and they flare often, so shallow transits are hard to detect, especially around faint M dwarfs. The Transiting Exoplanet Survey Satellite \citep[TESS;][]{Ricker2015} observes stars near the ecliptic poles for long intervals. Adding the transits of many sectors can reveal signals that are too weak to detect in any single sector or year.

This paper makes three contributions. First, we report a signal that is absent from the public lists we checked (Section~\ref{sec:search}): a 3.96-d, 0.1\%-deep dip near \tic, an M4 dwarf that earlier work linked to the Carina or Carina-Extended association \citep{Lee2022,Luhman2024}. Second, we show that the dip does not depend on one reduction or one modelling code, and find moderate evidence that it recurs in observations that played no part in the search. Third, we test which star dims: the TESS pixels favour \tic\ over every other modelled Gaia source within 90\arcsec, and resolved Gaia photometry, read with the same pixel model, argues against two of its three main neighbours.

We stress that the object is a \emph{planet candidate}. TESS photometry alone cannot exclude every astrophysical false positive, and we state which explanations remain open (Section~\ref{sec:discussion}). We also describe a second, weaker periodic dip near the same star (Section~\ref{sec:short}).

\section{Search} \label{sec:search}

Shallow transits of faint stars may emerge only when many sectors are combined, so we search the stars that TESS has observed the longest. We use the target lists of the full-frame-image (FFI) light curves from the TESS Science Processing Operations Center (SPOC), called TESS-SPOC \citep{Caldwell2020}, for Sectors 1--86. We select all stars that were observed in at least 30 sectors and were not known planet hosts on 2026 December 9, meaning no TESS Object of Interest \citep[TOI;][]{Guerrero2021}, no community TOI (CTOI) and no entry in the NASA Exoplanet Archive. From version 8 of the TESS Input Catalog \citep[TIC;][]{Stassun2019} we keep stars with radius $R_\star<0.7\,\Rsun$, TESS magnitude $T<13.5$ and contamination ratio $<0.15$. This gives 1673 stars, 90\% of them with TIC $T_{\rm eff}<4500$\,K.

\paragraph{Detrending}
For each star we take the TESS-SPOC light curves of all available sectors (27--43 per star, below 30 for two stars with missing files; quality flag 0) and average them into 10-min bins. We use the simple aperture photometry after pre-search data conditioning \citep[PDCSAP;][]{Jenkins2016}, which builds on methods developed for Kepler \citep{Smith2012,Stumpe2012,Stumpe2014}. The native cadence is 30\,min in Sectors 1--26, 10\,min in Sectors 27--55 and 200\,s from Sector 56. We detrend each sector with a biweight filter \citep[\texttt{wotan};][]{Hippke2019} whose window (0.50--0.72\,d) is three times the transit duration of a 60-d orbit, with a 0.5-d minimum. We remove points more than 4 scaled median absolute deviations (MAD) above the trend, mostly flares. Iterative Lomb--Scargle pre-whitening \citep{Lomb1976,Scargle1982}, which fits and subtracts the strongest periodic signals, then removes the remaining rotational modulation with up to five frequencies of three harmonics each at 0.5--20\,d$^{-1}$. It stops when the highest normalized power falls below 0.03.

\paragraph{Period search}
We run a box least-squares search \citep[BLS;][]{Kovacs2002} on 30-min bins over periods of 0.5--40\,d and select peaks at $0.52<P<38.5$\,d. The period grid and four trial durations scale with the transit duration expected for each star. We rank peaks by the signal detection efficiency (SDE), i.e.\ the BLS signal-to-noise ratio (SNR) relative to the running median and scatter of the SNR spectrum. If the top peak has SDE\,$\geq$\,9, we mask its transits and repeat the search, for at most three iterations.

\paragraph{Selection}
We keep signals with SDE\,$\geq$\,10, SNR\,$\geq$\,9 and at least three transits, and exclude harmonics of earlier peaks, period aliases common to many stars, periods near 0.5, 1, 13.7 and 27.4\,d, and radii above 30\,$\Rearth$. The 3.96-d peak of \tic\ has SDE $=11.83$ and SNR $=9.09$, just above the SNR cut. The cuts leave 62 signals on 60 stars.

\paragraph{Vetting}
Automatic tests reject signals with odd/even depth differences, a dip at phase 0.5, an in-transit centroid shift, dominance by a single event, a folded SNR of 8 or less, a duration above 1.8 times that of a central transit for the TIC density, or more than two peaks of SDE\,$\geq$\,12 on the star. Twenty-one signals pass. Eleven of these match the period of a SPOC two-minute threshold-crossing event (TCE) in the \href{https://archive.stsci.edu/tess/bulk_downloads/bulk_downloads_tce.html}{tables} of the Mikulski Archive for Space Telescopes \citep[MAST; for the underlying Kepler data validation methods, see][]{Twicken2018,Li2019}, and we reject seven more by eye as quasi-sinusoidal variability. Three signals remain. Two of them were already in public tables,\footnote{TIC~382098683 (4.352\,d; \citealt{Lafarga2026}, \url{https://zenodo.org/records/19661443}) and TIC~199547573 (2.643\,d; \url{https://github.com/eumemic/exoplanets}).} so this paper covers only the third, \tic.

\paragraph{Other peaks of \tic}
With the 3.96-d transits masked, the search of \tic\ returns two more peaks, both below the survey thresholds. The second ($P=1.261172$\,d, $T_0=2458325.6812$\,BJD$_{\rm TDB}$, duration 1.49\,h, depth 467\,ppm, SDE\,=\,9.3, SNR\,=\,7.7) recurs (Section~\ref{sec:short}) in the nine two-minute sectors that the search did not include (Sectors 87--98, the \emph{later sectors} below). The third ($P=14.7348$\,d, $T_0=2458327.0680$\,BJD$_{\rm TDB}$, depth 1258\,ppm, SDE\,=\,8.9, SNR\,=\,7.6) is almost as strong, yet the later sectors give only $32\pm261$\,ppm (white-noise error) at its original timing. The period is close to a beat of rotation and transits, $1/(1/P_{\rm rot}-4/P)$, but the peak is as strong without transit masks. Peaks of this strength can therefore be spurious in this star.

\paragraph{Catalogue checks}
None of the 25 entries for \tic\ in 134 SPOC two-minute TCE files at MAST (through Sector~109, checked on 2026 December 10) matches 3.962\,d or 1.261\,d to within 1\%, including factors of $k$ or $1/k$ for $k=2$--5 and ratios of $3/2$ or $2/3$. On 2026 December 18 we also found no entry for this star in the TOI and CTOI lists of the Exoplanet Follow-up Observation Program (ExoFOP) or in the NASA Exoplanet Archive planetary systems table. The star is also absent from the TESS-SPOC FFI lists of such events (Sectors 36--86). On the same day, searches of arXiv, OpenAlex and Zenodo by TIC, Gaia and UCAC4 number found no report of the signal earlier than version~1.0 of this work. The two public sources of the other signals list neither the 3.962-d nor the 1.261-d dip of this star. By position we found no transit, eclipse or planet-candidate entry within 100\arcsec\ in VizieR, including the variable star index VSX \citep{Watson2006} and the TESS eclipsing binary catalogue \citep{Prsa2022}, or in Gaia DR4. These checks cover public entries only. Seven of the 25 events are harmonics of the rotation period, and the others have periods of 11--425\,d.

\paragraph{Recovery tests}
Run blindly on TOI-700 \citep{Gilbert2020,Rodriguez2020,Gilbert2023}, the same pipeline recovers planets c, b and d as the top peaks of the first three iterations (SDE 68, 24 and 22). The automatic test for more than two strong peaks would have flagged TOI-700. It removes no signal that passes the other tests, but it biases the search against systems of three or more planets.

We also inject 84 periodic transit signals, one at a time, into the Sectors 1--69 FFI light curve of \tic\ after removing the candidate's transits ($\pm1.5$ total durations $T_{14}$), and count a recovery as a peak with SDE\,$\geq$\,9 in any of the three iterations within 1\% of $P$, $P/2$ or $2P$. Of 18 injections with the period, depth and duration of the candidate, 13 are recovered at $P$ and 3 at $P/2$ (median SDE 12.2, against 11.8 for the real signal), and ten pass both survey cuts. For 66 random injections ($P=1$--20\,d, 0.8--3\,$\Rearth$ for the TIC radius, impact parameter $b<0.9$), recovery rises from 0 of 20 below 1.5\,$\Rearth$ to 13 of 20 at 1.5--2.2\,$\Rearth$ and 21 of 26 at 2.2--3.0\,$\Rearth$. In 33 of the 34 failures among all 84 injections the strongest peak is the 1.261-d dip, so these fractions are specific to this star.

\section{How Young Is the Host?} \label{sec:star}

The planet radius scales with the stellar radius, and the interest of the system rests on its age. Table~\ref{tab:star} lists the properties of \tic. The star lies in the southern continuous viewing zone of TESS (ecliptic latitude $-84\degr$) and has two-minute data from 41 sectors between 2018 July and 2026 January, proposed by Guest Investigator programmes on cool dwarfs, stellar activity and young stars. The evidence below favours a young star. It does not settle the age, the membership or whether the star is single.

\begin{deluxetable}{lcc}
\tabletypesize{\scriptsize}
\tablewidth{0pt}
\tablecaption{Properties of \tic \label{tab:star}}
\tablehead{\colhead{Parameter} & \colhead{Value} & \colhead{Source}}
\startdata
Gaia DR3 / DR4 ID & 5477414712199334016 & 1, 9 \\
2MASS ID & J06383532$-$6233382 & 2 \\
R.A., Decl.\ (J2016.0) & 06:38:35.35, $-$62:33:37.7 & 1 \\
$\mu_{\alpha*}$ (mas\,yr$^{-1}$) & $6.796\pm0.033$ & 1 \\
$\mu_\delta$ (mas\,yr$^{-1}$) & $30.436\pm0.023$ & 1 \\
Parallax (mas) & $10.922\pm0.019$ & 1 \\
Distance, $1/\varpi$ (pc) & $91.56\pm0.16$ & 1 \\
$G$, BP$-$RP (mag) & 14.767, 2.905 & 1 \\
$T$ (mag) & $13.458\pm0.007$ & 3 \\
$J$, $H$, $K_s$ (mag) & 11.707, 11.182, 10.896 & 2 \\
RUWE (DR3 / DR4) & 1.087 / 1.004 & 1, 9 \\
$M_G$ above sequence (mag) & $1.18\pm0.41$ & 4 \\
$P_{\rm rot}$ (d) & 0.9281 (scatter 0.0012) & 4 \\
$L_\star$ ($\Lsun$) & $0.0233\pm0.0022$ & 4 \\
$T_{\rm eff}$ (K) & $3220\pm150$ & 4 \\
$R_\star$ ($\Rsun$) & $0.49\pm0.05$ & 4 \\
$M_\star$ ($\Msun$), free age & $0.18^{+0.10}_{-0.07}$ & 4 \\
$M_\star$ ($\Msun$), 30--45\,Myr & 0.26--0.31 & 4 \\
$\rho_\star$ (\gcc), free age & $2.2^{+2.2}_{-1.2}$ & 4 \\
$\rho_\star$ (\gcc), 30--45\,Myr & 3.9--5.3 (3.1--3.7) & 4 \\
TIC $R_\star$ ($\Rsun$) & $0.431\pm0.013$ & 3 \\
TIC $M_\star$ ($\Msun$) & $0.426\pm0.020$ & 3 \\
TIC $\rho_\star$ (\gcc) & $7.5\pm0.8$ & 3, 4 \\
Association & Carina / Carina-Ext. & 5, 6 \\
Adopted age (Myr) & 30--45 & 4, 6, 7, 8 \\
BANYAN $\Sigma$ $P_{\rm field}$ & 0.02\% / 43\% & 4 \\
Predicted RV (km\,s$^{-1}$) & $21.5\pm1.2$ / $24.7\pm0.7$ & 4 \\
DR4 RV (km\,s$^{-1}$) & $20.8\pm4.2$ & 9 \\
SDSS RV, corrected (km\,s$^{-1}$) & $21.7\pm3.9$ & 4, 10 \\
Spectral type & M4.0 & 10 \\
BOSS Net $T_{\rm eff}$ (K), $\log g$ & $3254\pm34$, $4.77\pm0.07$ & 10 \\
H$\alpha$ emission (\AA) & $5.6\pm0.3$ & 4 \\
Na\,\textsc{i} 8190 / Li\,\textsc{i} 6708 (\AA) & $3.15\pm0.26$ / $<0.4$ & 4 \\
\enddata
\tablecomments{Sources: (1) Gaia DR3 \citep{Gaia2016,Gaia2023}; (2) 2MASS \citep{Skrutskie2006}; (3) TIC v8 \citep{Stassun2019}; (4) this work; (5) \citet{Lee2022}; (6) \citet{Luhman2024}; (7) \citet{Wood2023}; (8) \citet{Bell2015}; (9) Gaia DR4 \citep{Gaia2026,Sartoretti2026}; (10) SDSS DR20 \citep{SDSS2026}. The DR4 velocity has an outlier score of 0.45. BANYAN~$\Sigma$ values use no velocity and are given for the \citet{Gagne2026} / \citet{Gagne2018} models; the predicted radial velocities (RVs) are for the most likely hypothesis of each model set (Platais~8 corona / Carina). The derived parameters assume a single young star; BHAC15 tracks \citep{Baraffe2015}, without and with the 30--45\,Myr association age as a constraint (for $\rho_\star$ at 30--45\,Myr, the self-consistent track value is followed in parentheses by the value using the Stefan--Boltzmann $R_\star=0.49\,\Rsun$). The sequence offset quotes the population scatter. The error of the TIC density treats the TIC mass and radius errors as independent. Distance is the uncorrected inverse parallax.}
\end{deluxetable}

\begin{figure}
\centering\includegraphics[width=0.94\columnwidth]{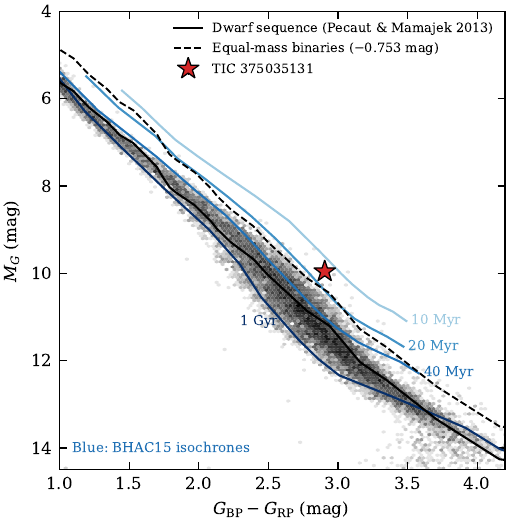}
\caption{Gaia DR3 colour--magnitude diagram. Grey: random 10\% of Gaia DR3 stars within 100\,pc (parallax SNR\,$>$\,10, RUWE\,$<$\,1.4). Black solid line: empirical dwarf sequence \citep{Pecaut2013}; dashed line: the same shifted by $-0.753$\,mag (equal-mass binaries). Blue lines: BHAC15 isochrones for 10, 20 and 40\,Myr and 1\,Gyr \citep{Baraffe2015}. At BP$-$RP\,$\approx$\,2.9 the 1-Gyr model lies $\sim$0.9\,mag below the empirical sequence, so we read no age from the isochrones. Red star: \tic, 1.2\,mag above the dwarf sequence (error bars are smaller than the symbol).\label{fig:cmd}}
\end{figure}

\paragraph{Height above the main sequence}
In the colour--magnitude diagram of Gaia DR3 \citep[Figure~\ref{fig:cmd};][]{Gaia2016,Gaia2023} the star lies $1.18$\,mag above the empirical dwarf sequence at its colour, where the sequence itself scatters by 0.41\,mag. The sequence is the \href{https://www.pas.rochester.edu/~emamajek/EEM_dwarf_UBVIJHK_colors_Teff.txt}{2022.04.16 update} of the dwarf table of \citet{Pecaut2013}, and we neglect extinction. We compare it with the other Gaia DR3 stars within 100\,pc that have good astrometry (parallax $\varpi/\sigma>10$ and renormalized unit weight error RUWE\,$<$\,1.4) and a similar colour. The colour BP$-$RP, between Gaia's blue and red photometers, must lie within 0.05\,mag of the target's 2.905. Only 1.0\% of these stars (133/13,463) lie at least this high.

Multiplicity is the main alternative to youth. The star lies 0.42\,mag above the sequence of equal-mass binaries, roughly one field-sequence width, and an equal triple would lie at its height, so the diagram alone does not exclude an old multiple. A tidally locked pair would also rotate fast and be active, and a planet at 3.96\,d would then have to orbit both stars. Gaia DR3 shows no sign of a second star: the percentage of observations with a double peak (\texttt{ipd\_frac\_multi\_peak}) is 0, the BP/RP flux excess is normal \citep{Riello2021} and no other source lies within 18\arcsec. A close or faint companion could still escape these tests.

\paragraph{Membership}
Studies of Gaia astrometry without a radial velocity list the star as a likely member of Carina \citep[Table~B1 of][]{Lee2022}, an adopted member of Carina-Extended \citep[Table~3 of][]{Luhman2024} and a member of the Theia~113 string \citep[Table~1 of][]{Kounkel2019}. \citet{Luhman2024} derives a joint lithium-depletion age of $33.7^{+2.0}_{-1.9}$\,Myr for Carina-Extended/Columba/$\chi^1$\,For and lists an X-ray counterpart of \tic\ in the eROSITA DR1 catalogue \citep{Merloni2024}. For Carina itself, stellar evolution models give $13.3^{+1.1}_{-0.6}$\,Myr \citep{Booth2021}, isochrones $45^{+11}_{-7}$\,Myr \citep{Bell2015} and the lithium-depletion boundary $41.5\pm3.2$\,Myr \citep{Wood2023}. Guided by the lithium results, we adopt 30--45\,Myr as a working range conditional on membership.

BANYAN~$\Sigma$ compares the position and motion of a star with models of young associations and of the field. We run it with Gaia DR3 astrometry and no radial velocity. The current models from the Montreal Open Clusters and Associations database \citep[MOCAdb;][]{Gagne2026} give a field probability of 0.023\%. The most likely groups are the Platais~8 corona (60.3\%), the Fornax--Horologium/Carina/Columba node (19.3\%), Carina (9.3\%) and Greater Sco--Cen subgroup~2 (6.5\%). The original models \citep{Gagne2018} give 42.5\% for the field, 56.8\% for Carina and 0.6\% for Carina-Near. Most of the probability in both sets lies in the Carina/Columba/Platais~8/Austral complex \citep{Gagne2021,Kerr2022,Luhman2024}, called the Carina complex below. The Sco--Cen subgroup lies outside it.

The value of 0.023\% is not a calibrated probability. Of 2000 random Gaia DR3 stars within 25\degr\ ($9.5<\varpi<12.5$\,mas, $\varpi/\sigma>10$, RUWE\,$<$\,1.4), 0.45\% (9) have a field probability as low as \tic\ with the current models and 4.6\% (91) with the original ones. The current models are much more permissive: 21\% of these stars get a field probability below 50\%.

\citet{Platais1998} estimated an age of about 60\,Myr for the Platais~8 cluster, and MOCAdb assigns this age to its corona. For the cluster itself it lists $33.7^{+2.0}_{-1.9}$\,Myr \citep{Gagne2026}, equal to the lithium age above, and \citet{Luhman2024} includes Platais~8 in Carina-Extended. We therefore keep 30--45\,Myr and treat 60\,Myr as an older limiting case. At 60\,Myr and our luminosity, the BHAC15 tracks \citep{Baraffe2015} give $R_\star\simeq0.43\,\Rsun$ and $\rho_\star\simeq6.5$\,\gcc.

\paragraph{Gaia DR4}
The Gaia DR4 position at J2017.5 agrees within 1\,mas with the propagated DR3 position. DR4 classifies the star as a \texttt{SOLARLIKE} variable \citep{Gaia2026}. Its planetary-transit, exoplanet-candidate, eclipsing-binary and orbit tables do not list it. Its source environment analysis finds a single point source (\texttt{sea\_env\_flag} $=0$). In the injection tests of that analysis for primaries of $G=13.5$--15.5, half of the companions are recovered at contrasts of 3.9--4.6\,mag between $0\farcs4$ and $1\farcs45$, 3.2\,mag at $0\farcs25$ and 0.6\,mag at $0\farcs15$ (\citealt{Harrison2026}; digitized from their Figure~2). These averages are not a contrast curve for this star.

The DR4 low-mass star catalogue \citep{GaiaGBMS2026} gives the Platais~8 corona a score of 0.99976 (\texttt{banyan\_best\_group\_prob}). Our run of the 2026 models on the DR4 astrometry gives this value for all young associations together and only 0.605 for the corona alone.

\paragraph{Archival spectrum}
Data Release~20 of the Sloan Digital Sky Survey \citep[SDSS;][]{Kollmeier2026,SDSS2026} contains one optical spectrum of \tic, selected as an eROSITA X-ray source and observed with the BOSS spectrograph \citep{Smee2013} on the 2.5-m du Pont telescope (2024 March 10, 900\,s, resolving power $\approx$1900, SNR $\approx$ 24 per pixel). The SDSS M-dwarf classifier gives type M4.0, in line with the colour ($\sim$M3.5--M4). H$\alpha$ is in emission with an equivalent width of $5.6\pm0.3$\,\AA.

\begin{figure}
\centering\includegraphics[width=\columnwidth]{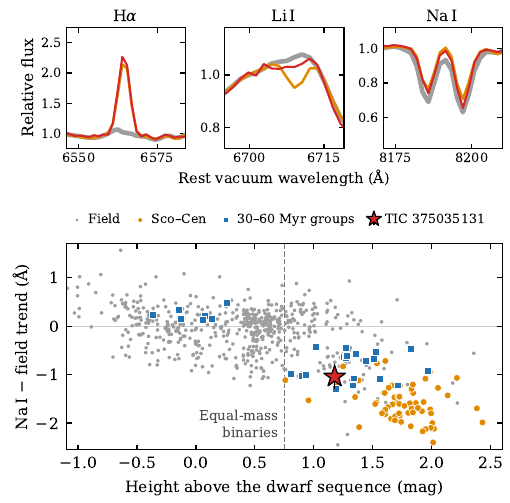}
\caption{SDSS spectrum of \tic\ and M3.5--M4.5 dwarfs within 0.1\,mag of its colour. Top: \tic\ (red) and the median spectra of field stars (grey) and Lower Centaurus--Crux candidates (orange), relative to the local continuum and at rest in vacuum. Bottom: strength of Na\,\textsc{i} 8190\,\AA\ relative to the field trend with colour, with a $1\sigma$ error for \tic. Orange points (Sco--Cen) are candidate members of Lower Centaurus--Crux, Upper Centaurus--Lupus and Upper Corona Australis (10--16\,Myr; the text and the top panel use the first group only), blue squares candidate members of Carina, Tucana--Horologium, IC~2602, Platais~8 and Octans. Above 0.4\,mag all field stars are shown, below it only a random subset.\label{fig:spec}}
\end{figure}

The Na\,\textsc{i} doublet near 8190\,\AA\ weakens at low gravity and also depends on metallicity \citep{Schlieder2012}. We compare \tic\ with 1011 SDSS M3.5--M4.5 dwarfs classified by kinematics with the original BANYAN~$\Sigma$ models (Figure~\ref{fig:spec}), matched by colour but not by metallicity. The equivalent width of \tic\ is $3.15\pm0.26$\,\AA, 1.04\,\AA\ below the field trend with colour. Absorption is weaker in 43 of 46 candidate members of Lower Centaurus--Crux ($\sim$15\,Myr, median 2.49\,\AA) and similar in 26 candidates in 30--60-Myr groups (median 3.49\,\AA), seven of which lie near the dwarf sequence and may be field stars.

Equally weak absorption is rare in the field. Within 0.1\,mag of the target's colour, 8 of 291 random field stars show it. Seven of the eight lie more than 1\,mag above the dwarf sequence and may themselves be young. Among all SDSS field stars at this colour, 3 of 173 show it at 0.5--1\,mag above the sequence, where equal-mass binaries lie (0 to 13 stars if our measurement shifts by its error). At 1--1.4\,mag, the height of \tic, 7 of 57 stars show it. The binary fractions of these samples are unknown.

We detect no lithium. Relative to the median field spectrum within 0.06\,mag in BP$-$RP, Li\,\textsc{i} 6708\,\AA\ has an equivalent width of $0.13\pm0.16$\,\AA\ (one-sided Gaussian 95\% limit $0.4$\,\AA), compared with a median of 0.50\,\AA\ in Lower Centaurus--Crux. The limit uses the larger of the simulated error and the field scatter, and the simulations hold the calibration and the lithium template fixed. We interpolate the single-star BHAC15 tracks at our luminosity and find that 99.2\% of the initial lithium remains at 15\,Myr and 90\% is gone by 21.6\,Myr. The missing line thus mildly favours an age above $\sim$20\,Myr in these models. Yet 15 of the 46 Lower Centaurus--Crux candidates have equally weak lithium, including three with sodium as strong as that of \tic, so the spectrum alone cannot establish the age.

One pipeline value points the other way. The BOSS Net pipeline of SDSS \citep{Sizemore2024} gives $T_{\rm eff}=3254\pm34$\,K, close to our value, and $\log g=4.77\pm0.07$. Our single-star solutions imply $\log g=4.3\pm0.2$ without an age constraint, 4.54 at 30\,Myr and 4.65 at 45\,Myr. At our luminosity and temperature, $\log g=4.77$ would require $0.52\,\Msun$ for one star, too massive for type M4, or $0.26\,\Msun$ for each star of an equal-mass pair. We give this value little weight. It lies only 0.12\,dex above the 45-Myr prediction, the tracks give the stars of an equal-mass pair only $\log g\approx4.6$, and the pipeline ties the gravities of young stars to different models (MIST isochrones). It neither shows nor excludes a pair.

\paragraph{Radial velocity}
The DR4 single-star velocity, $20.8\pm4.2$\,km\,s$^{-1}$ from 31 visits \citep{Sartoretti2026}, has an outlier score of 0.45 (higher is less reliable). After outlier rejection, the 13 remaining single-visit velocities scatter by 99\,km\,s$^{-1}$, with a mean quoted error of 17\,km\,s$^{-1}$. Of 3946 similar DR4 stars, 9\% scatter at least as much, and DR4 flags none of the individual velocities as valid, so we infer no orbit from them.

SDSS gives an independent $26.2\pm3.9$\,km\,s$^{-1}$. M4.0 dwarfs observed with the same telescope have SDSS velocities $4.5\pm0.3$\,km\,s$^{-1}$ above Gaia DR3 (355 stars), so we correct it to $21.7\pm3.9$\,km\,s$^{-1}$. The mean of both, $21.3\pm2.9$\,km\,s$^{-1}$, lies within $0.1\sigma$ and $1.1\sigma$ of the two kinematic predictions in Table~\ref{tab:star}. Such a velocity is also common in this region: 407 of 3714 Gaia DR3 stars within 25\degr\ and at $9.5<\varpi<12.5$\,mas (11\%) lie within one standard error. Including it gives BANYAN~$\Sigma$ field probabilities of 0.05\% with the current models and 36\% with the original ones. The velocities are a consistency check. They cannot distinguish the two associations or exclude a spectroscopic binary.

\begin{figure}[!htbp]
\centering\includegraphics[width=0.82\columnwidth]{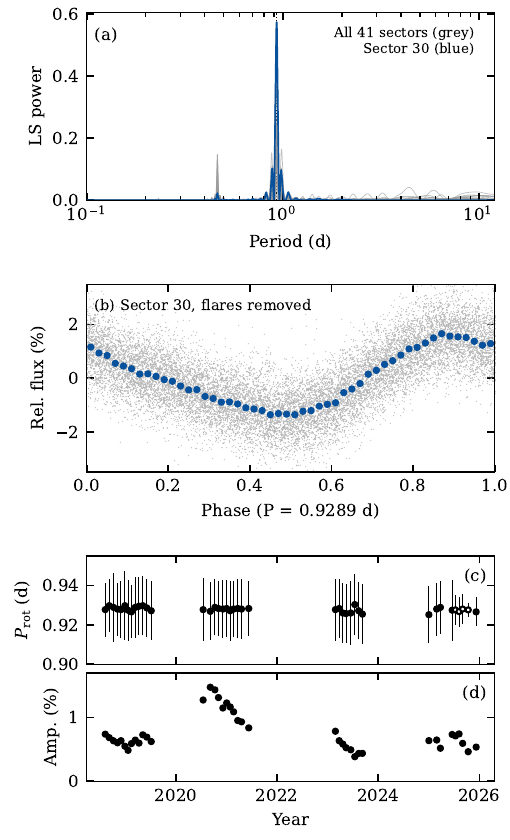}
\caption{Rotation of \tic\ from SPOC two-minute photometry. (a) Lomb--Scargle periodograms of all 41 sectors (grey), with Sector~30 highlighted (blue). (b) Sector~30 folded on its rotation period (grey: data with flares removed; blue: 50 phase bins). (c) Rotation period per sector. Error bars are the half width at half maximum of the periodogram peak. Open symbols mark sectors where the highest peak is at $P_{\rm rot}/2$, with period and error doubled. (d) Half peak-to-peak amplitude of a two-harmonic fit per sector.\label{fig:rot}}
\end{figure}

\paragraph{Rotation and activity}
The median rotation period across 41 sectors is $0.9281$\,d with a scatter of 0.0012\,d, after we double the dominant half-period peaks in Sectors~94--97 (Figure~\ref{fig:rot}). Gaia, which resolves the neighbours, gives the same period. The strongest peak between 0.5 and 2\,d in its 63 clean DR4 $G$ epochs of \tic\ lies at 0.9277\,d (permutation $p=0.009$, or 0.08 with one epoch per visit), and TIC~375035134 and 375035130 show no such signal. This supports \tic\ as the source of the rotation signal. We measure semi-amplitudes of 0.4--1.5\% and find $\sim$0.17 flares per day with peak amplitudes above $\sim$2.5\%. Earlier studies reported variable rotational amplitude \citep{Ramsay2024} and flares \citep[Table~2 of][]{Gunther2020} for this star. Rapid rotation and magnetic activity are consistent with youth \citep{Newton2016,Newton2017}, but we infer no precise age from them.

\paragraph{Radius, mass and density}
The TIC uses main-sequence relations \citep{Mann2015,Mann2019} for the radius and mass of \tic, which may be unreliable for an over-luminous star. We instead derive the luminosity from $K_s$ with the bolometric correction of the \citet{Pecaut2013} table and adopt $T_{\rm eff}=3220\pm150$\,K from BP$-$RP with the same table. The uncertainty allows for differences between dwarf and pre-main-sequence temperature scales. The Stefan--Boltzmann law then gives $R_\star=0.49\pm0.05\,\Rsun$.

The mass depends on the age (Table~\ref{tab:star}). Interpolating the non-magnetic BHAC15 tracks in ($T_{\rm eff}$, $L_\star$) without an age constraint gives $M_\star=0.18^{+0.10}_{-0.07}\,\Msun$ at $\sim$15\,Myr, an age the missing lithium disfavours. At 30--45\,Myr the same tracks give $0.26$--$0.31\,\Msun$, $R_\star=0.44$--$0.45\,\Rsun$ and $T_{\rm eff}=3360$--3420\,K, within 1--1.5$\sigma$ of our temperature. Magnetic models give higher masses for young M dwarfs \citep{Feiden2016}, and we do not use them.

These solutions imply single-star densities from 2.2\,\gcc\ (free age) to 3.9--5.3\,\gcc\ (30--45\,Myr, track radii), or 3.1--3.7\,\gcc\ if the association-age masses are combined with our Stefan--Boltzmann radius. The TIC values give $7.5\pm0.8$\,\gcc. Each star of an unresolved equal-mass pair would have $R\approx0.35\,\Rsun$, $\rho_\star\approx5.6$\,\gcc\ and an age of $\sim$30--100\,Myr. We adopt $R_\star=0.49\pm0.05\,\Rsun$, which does not rely on an age, and also quote planet radii for the track and TIC radii.

\section{Is the Signal Real?} \label{sec:signal}

A shallow dip can come from noise, from stellar rotation or from the data processing. We therefore test whether it appears in three reductions, returns in later sectors, has the shape of a transit and survives a separate analysis.

\subsection{Three Reductions} \label{sec:detect}

We analyse the SPOC two-minute PDCSAP light curves of all 41 sectors in which \tic\ was observed (Sectors 1--13, 27, 29--37, 39, 62--69, 87, 89, 90 and 93--98; 643,713 cadences with quality flag 0, each sector normalized by its median). PDCSAP fluxes are corrected for crowding by known TIC sources (the target supplies a fraction \texttt{CROWDSAP}\,=\,0.69--0.90 of the aperture flux). Two other reductions of the same observations serve as checks: the TESS-SPOC FFI light curves and the Quick-Look Pipeline \citep[QLP;][]{Huang2020a,Huang2020b,Kunimoto2021,Kunimoto2022}.

\paragraph{Detrending}
Our primary detrending, \texttt{pw\_bw03} (\texttt{pw} for pre-whitening, \texttt{bw03} for a 0.3-d biweight), removes the 0.928-d spot modulation in two steps. Iterative Lomb--Scargle pre-whitening works sector by sector (0.5--20\,d$^{-1}$, up to five frequencies with three harmonics each, the stopping rule of Section~\ref{sec:search}, fitted jointly by linear least squares), and a 0.3-d biweight filter follows. Both steps are fitted only outside masks centred on the predicted transits and on phase 0.5, and the trend is interpolated across the masks. The mask half-width is $0.75\,T_{14}+3\sigma_{\rm pred}$ (2.1--3.0\,h), where $T_{14}=2.27$\,h is a preliminary duration from an all-sector trapezoid fit and $\sigma_{\rm pred}$ is the uncertainty of the predicted time from the fit in Section~\ref{sec:oos}. We clip points more than $5\sigma$ (robust) away in either direction and refit the trend twice (0.12\% of cadences).

We first chose \texttt{pw\_bw03} for its low out-of-transit noise. Two variants test this choice: the same pre-whitening with a 0.5-d biweight (\texttt{pw\_bw05}) and a 0.5-d biweight alone (\texttt{bw05}). On 1--2\,h scales, the time-averaging red-noise factor \citep{Pont2006,Winn2008} of the out-of-mask residuals is $\beta=1.26$ for \texttt{pw\_bw03} and 2.41 for \texttt{bw05}, whose window exceeds $P_{\rm rot}/2$ and leaves strong rotational residuals.

\begin{figure*}[!htbp]
\centering\includegraphics[width=0.85\textwidth]{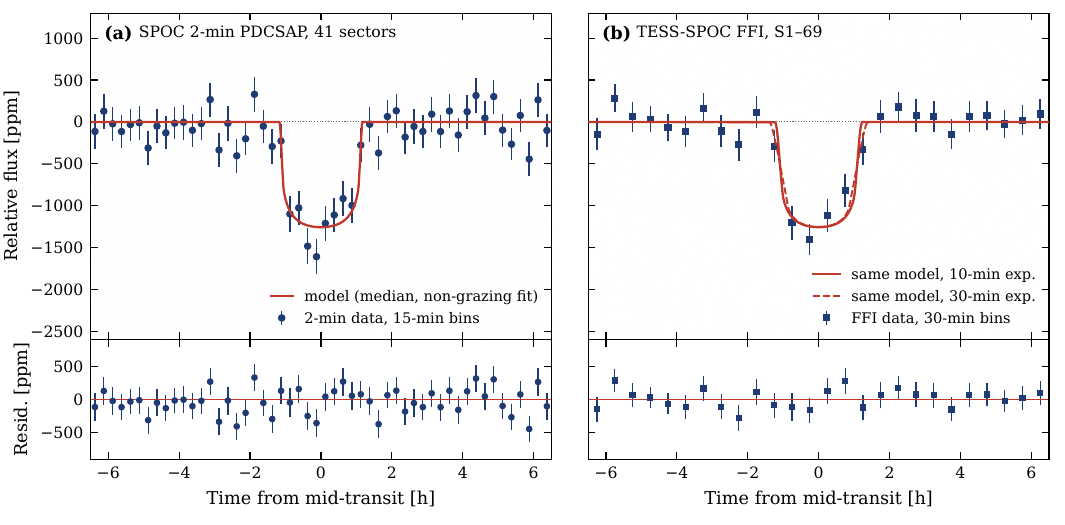}
\caption{Phase-folded transit light curves of \tic. Red: transit model at the median parameters of the non-grazing fit (Section~\ref{sec:fit}). (a) SPOC two-minute PDCSAP data of all 41 sectors in 15-min bins (blue) and residuals below, relative to the fitted out-of-transit baseline $f_0$. (b) TESS-SPOC FFI data of Sectors 1--69 in 30-min bins. The model is the one in (a), averaged over 10-min (solid) and 30-min (dashed) bins. The FFI data set only the zero level in (b), not the transit geometry. Error bars show standard errors of the bin means, from the in-bin scatter.\label{fig:transit}}
\end{figure*}

\paragraph{Depth and noise}
Our statistic is the \emph{box depth} $D$, the inverse-variance-weighted mean flux deficit in a 1.82-h box ($0.8\times2.27$\,h) at the predicted transits. To calibrate its scatter, we repeat the detrending and the measurement at 522 phase offsets in $\phi\in[0.12,0.88]$ that avoid phase 0.5 ($|\phi-0.5|\geq0.05$). Each trial masks the transit and up to four trial windows spaced by $\sim$0.19 in phase, so that masks never collide. The masks cover 22--32\% of the cycle, against 9--13\% in the main run. With one trial window at a time, to match the main run, the primary detrending scatters by 126\,ppm for all sectors and 233\,ppm for Sectors 87--98, and its scores in Table~\ref{tab:detect} become 9.1 and 4.6.

The shifted depths $D_{\rm null}$ form an empirical null with scatter $\sigma_{\rm null}$. We quote the standardized depth $(D-\langle D_{\rm null}\rangle)/\sigma_{\rm null}$ in units written $\sigma_{\rm emp}$. It is not a Gaussian tail probability: adjacent offsets overlap, and even separate boxes can be correlated by detrending and variability. Most null means lie slightly below zero because positive flare tails survive clipping, which matches the fitted baseline offset $f_0$ in Section~\ref{sec:fit}.

\begin{deluxetable*}{lcccccc}
\tabletypesize{\scriptsize}
\tablewidth{0pt}
\tablecaption{Box-depth detections of \tic\ at the fitted FFI ephemeris \label{tab:detect}}
\tablehead{
\colhead{Data set / subset} & \colhead{Detrend.} & \colhead{Transits} & \colhead{Depth $\pm$ white} & \colhead{Null $\sigma$ ($\times$white)} & \colhead{Null mean} & \colhead{$\sigma_{\rm emp}$ (raw)} \\
 & & & \colhead{(ppm)} & \colhead{(ppm)} & \colhead{(ppm)} &
}
\startdata
SPOC 2-min, all 41 sectors & \texttt{pw\_bw03} & 227 & $1091\pm75$ & 125 (1.67) & $-63$ & 9.3 (8.8) \\
\quad S1--13 (2018--2019) & \texttt{pw\_bw03} & 69 & $955\pm135$ & 200 (1.48) & $-87$ & 5.2 (4.8) \\
\quad S27--39 (2020--2021) & \texttt{pw\_bw03} & 59 & $1056\pm142$ & 211 (1.49) & $-66$ & 5.3 (5.0) \\
\quad S62--69 (2023) & \texttt{pw\_bw03} & 41 & $1448\pm176$ & 394 (2.23) & $-44$ & 3.8 (3.7) \\
\quad S87--98 (2024--26, later sectors) & \texttt{pw\_bw03} & 58 & $1039\pm152$ & 218 (1.43) & $-45$ & 5.0 (4.8) \\
\quad S1--69 (searched sectors) & \texttt{pw\_bw03} & 169 & $1108\pm86$ & 163 (1.91) & $-69$ & 7.2 (6.8) \\
TESS-SPOC FFI, S1--69 (32 sectors) & \texttt{pw\_bw03} & 167 & $1006\pm88$ & 157 (1.78) & $-46$ & 6.7 (6.4) \\
QLP, all 39 sectors & biweight & \nodata & $1154\pm114$ & 147 (1.30) & $-67$ & 8.3 (7.8) \\
\quad QLP S87--98 (later sectors) & biweight & \nodata & $1212\pm204$ & 318 (1.56) & $-84$ & 4.1 (3.8) \\
\hline
SPOC 2-min, all / S87--98 & \texttt{pw\_bw05} & 227 / 58 & $1065\pm75$ / $957\pm153$ & 120 / 216 & $-87$ / $-53$ & 9.6 (8.9) / 4.7 (4.4) \\
SPOC 2-min, all / S87--98 & \texttt{bw05} & 227 / 58 & $1028\pm79$ / $839\pm162$ & 207 / 463 & $-62$ / $-42$ & 5.3 (5.0) / 1.9 (1.8) \\
\enddata
\tablecomments{Inverse-variance-weighted mean flux deficit in a 1.82-h box ($0.8\times2.27$\,h) evaluated at the fitted FFI ephemeris (Sectors 1--69, initial masks informed by all sectors, Section~\ref{sec:oos}). Depth errors assume white noise, and ``$\times$white'' is the ratio of the null scatter $\sigma_{\rm null}$ to them. The last column gives the standardized depth $(D-\langle D_{\rm null}\rangle)/\sigma_{\rm null}$; values in parentheses omit the null-mean subtraction ($D/\sigma_{\rm null}$). SPOC 2-min and FFI nulls use 522 phase offsets that span $\approx$35 box widths, and QLP uses 266 offsets with one mask at a time ($\approx$41 box widths). Neighbouring offsets are correlated, so ranks among them are only descriptive. Only the \texttt{bw05} row for S87--98 has control depths at least as large as the measured one (11 of 522).}
\end{deluxetable*}

All three reductions recover the signal at consistent depths (Table~\ref{tab:detect}, Figure~\ref{fig:transit}). For QLP we use \texttt{KSPSAP\_FLUX} up to Sector 55 and \texttt{DET\_FLUX} from Sector 56, a 0.5-d biweight and fixed $0.75\times2.27$\,h masks moved one at a time. From Sector~94, QLP uses the TESS--Gaia Light Curve method \citep{Han2023}, according to its \href{https://archive.stsci.edu/hlsp/qlp}{MAST page}. In the two-minute data the depth agrees across all four TESS observing seasons ($\chi^2=1.25$ for 3 d.o.f.\ with the empirical errors; Figure~\ref{fig:epochs}a). The two pre-whitened filters have similar null scatter, so the gain over \texttt{bw05} comes from the pre-whitening and not from the window length.

We also test a per-sector Gaussian process \citep[rotation plus damped-oscillator kernel;][]{ForemanMackey2017,ForemanMackey2018} but do not use it, because three of its median hyperparameters reach their optimization bounds. We report its results because they are less favourable: the all-sector depth is similar ($1023\pm171$\,ppm, 6.3\,$\sigma_{\rm emp}$), but Sectors 87--98 alone give only 2.3\,$\sigma_{\rm emp}$. The odd minus even contrast is $+769\pm363$\,ppm ($2.6\,\sigma_{\rm emp}$, or 2.1 without subtracting the null mean), and only one of 600 controls deviates as much.

\paragraph{Odd and even transits}
The primary detrending gives $1107\pm106$\,ppm for odd and $1075\pm105$\,ppm for even transits (white-noise errors), and none of these reductions shows a significant contrast: odd minus even is $+32\pm289$, $+85\pm273$ and $-262\pm377$\,ppm for \texttt{pw\_bw03}, \texttt{pw\_bw05} and \texttt{bw05}, $-136\pm301$\,ppm for the FFI data and $-493\pm478$\,ppm for QLP (empirical errors). QLP gives $919\pm157$ and $1413\pm165$\,ppm, but 91 of its 266 shifted phases deviate at least as much.

\paragraph{Secondary eclipse}
An eclipsing binary with a period of 3.96\,d could show a second eclipse, at phase 0.5 if the orbit is circular. There we measure a box depth of $16\pm125$\,ppm (empirical error), for nominal $2\sigma$ limits of $\approx$270\,ppm raw and $\approx$330\,ppm relative to the null mean. The deepest 1.82-h box at the scanned off-transit phases is 273\,ppm (at $\phi=0.233$). An eccentric secondary could differ in phase and duration, and we derive no limit over all phases.

\subsection{Later Sectors} \label{sec:oos}

The search tested 1673 stars with a median of 189,481 periods per star and, at the discovery period of \tic, 174 box positions for four durations. These trials overlap. As a control we repeated the first search pass on the residuals of this star turned upside down, and on 500 versions without the 3.962-d events in which the flux series of each sector was shifted cyclically in time by a random amount. In none of them did any period meet both survey cuts (highest SDE 9.97 and SNR 8.4 among the strongest peaks of the shifted versions; the inverted data reach SNR 10.0 but only SDE 9.5). This test covers one star and gives no false-alarm rate of the survey. A cleaner test uses the nine two-minute light curves from Sectors 87--98 (2024 December to 2026 January), which the search did not include. Table~\ref{tab:recur} collects these tests. They are retrospective, because the analysis protocol evolved after we inspected the later data.

\begin{deluxetable}{llrcr}
\tabletypesize{\scriptsize}
\tablewidth{0pt}
\tablecaption{Box-depth tests of the recurrence in Sectors 87--98 \label{tab:recur}}
\tablehead{\colhead{Timing} & \colhead{Filter or code} & \colhead{Depth (ppm)} & \colhead{Score} & \colhead{As deep}}
\startdata
Original search & \texttt{pw\_bw03} & $742\pm155$ & 4.2 (4.2) & 0/20,000 \\
 & \texttt{pw\_bw05} & $789\pm156$ & 3.9 (4.1) & 0/20,000 \\
 & \texttt{bw05} & $801\pm165$ & 2.9 (3.4) & 54/20,000 \\
 & second code & $764\pm217$ & 2.9 & 7/1024 \\
Fitted FFI & \texttt{pw\_bw03} & $1039\pm152$ & 5.0 & 0/522 \\
 & \texttt{pw\_bw05} & $957\pm153$ & 4.7 & 0/522 \\
 & \texttt{bw05} & $839\pm162$ & 1.9 & 11/522 \\
 & Gaussian process & $928\pm150$ & 2.3 & 4/600 \\
 & QLP, biweight & $1212\pm204$ & 4.1 & 0/266 \\
 & second code & $951\pm217$ & 3.8 & 0/1024 \\
Second code, S1--69 & second code & $389\pm217$ & 1.4 (1.5) & 78/1024 \\
\enddata
\tablecomments{Errors assume white noise. Score: depth above the control mean in units of the control scatter. The last column counts controls at least as deep. The first three rows use no transit mask and random ephemerides, or phase shifts only (in parentheses). Without Sector 93, the deepest, these three score 3.6, 3.6 and 2.7 (phase shifts). The second code uses 1024 phase shifts of at least 0.4\,d; in the last row, 1.4 comes from control ephemerides fixed before the fit, and 1.5 and the count from the phase shifts. The masks of the fitted FFI rows were placed with information from all sectors.}
\end{deluxetable}

\paragraph{Original search timing}
The first test takes the period, epoch and duration directly from the search of Sectors 1--69 ($P=3.962088279$\,d, $T_0=2458328.724249$\,BJD$_{\rm TDB}$, $T_{14}=2.186$\,h). We pre-whiten the rotation signal and apply a 0.3-d biweight, both without masking any transit (the \emph{unmasked} test below), clip symmetrically at $5\sigma$ and measure the mean deficit in a box of $0.8\,T_{14}$. The depth is $742\pm155$\,ppm (white-noise error). Without a mask the filter absorbs part of the dip, which can reduce the depth relative to Table~\ref{tab:detect}.

We evaluate the same statistic on the same residuals for 20,000 random ephemerides with uniform phase and period over 3--5\,d, excluding periods within 2\% of $P$, $0.8P$, $1.25P$ and integer or half-integer multiples of $P_{\rm rot}$. None matches either the depth or its ratio to the white-noise error. The controls have a mean of $-82$\,ppm, a standard deviation of 197\,ppm and a maximum of 598\,ppm, so the dip stands 4.2 standard deviations above them. The dip thus ranks first among 20,001 values, and the one-sided 95\% binomial upper limit on the chance of such a depth is $1.5\times10^{-4}$. Both numbers hold only for this restricted ensemble and do not measure the probability of a planet. Controls that keep the period and shift only the phase give the same score, and the other filters give 2.9--4.1 (Table~\ref{tab:recur}).

\begin{figure*}[!htbp]
\centering\includegraphics[width=0.86\textwidth]{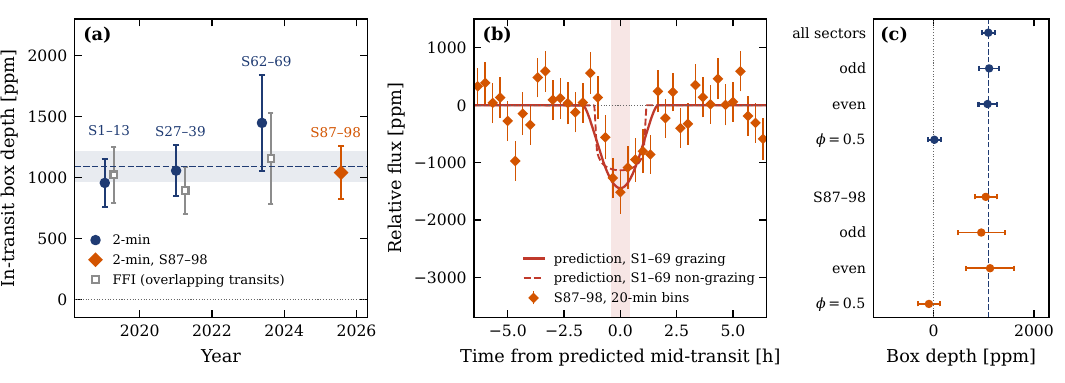}
\caption{The dip in each observing season and in the later sectors. (a) Box depth per season in SPOC two-minute data (circles; later sectors as orange diamond) and in TESS-SPOC FFI data (open squares, overlapping transits), with $1\sigma$ errors from the empirical null. Dashed line and shaded band: all-sector two-minute depth $\pm1\sigma_{\rm null}$. (b) Two-minute data of the later sectors alone, folded on the fitted FFI ephemeris of Section~\ref{sec:oos} (20-min bins; error bars show standard errors of the bin means). Red lines: the most probable sampled grazing (solid) and non-grazing (dashed) shapes from the two-minute data of Sectors 1--69, placed at the FFI times. Vertical band: $\pm1\sigma$ uncertainty of the FFI time ($\pm25$\,min). (c) Box depths in all sectors (blue) and in the later sectors (orange), for all, odd and even transits and at phase 0.5. Error bars show the null scatter of each subset, except at phase 0.5, where they use the noise factor of its sectors. The odd and even nulls are anticorrelated ($r=-0.15$ for all sectors and $-0.57$ for Sectors 87--98), which widens the errors of their difference.\label{fig:epochs}}
\end{figure*}

\paragraph{Fitted timing}
For Table~\ref{tab:detect} and Figure~\ref{fig:epochs} we refine the timing by fitting the Sectors 1--69 FFI fluxes. The initial masks use $P=3.962064$\,d and $T_0=2459291.5220$\,BJD$_{\rm TDB}$ from a preliminary two-minute refinement of all 41 sectors, so the later data inform the preprocessing. We integrate a circular \texttt{batman} model \citep{Kreidberg2015} over the effective 30-min and 10-min FFI bins and sample it with \texttt{emcee} \citep{ForemanMackey2013}, with uniform priors of $\pm0.01$\,d on the period and $\pm0.1$\,d on the epoch around these values and per-season empirical error inflation. The shape parameters do not converge and are not used. The timing chains span $>120$ autocorrelation times and give $P=3.962035\pm0.000036$\,d and $T_0=2459160.7757\pm0.0050$\,BJD$_{\rm TDB}$. Propagated 380--476 epochs forward, the timing uncertainty is 22--27\,min.

At this ephemeris the later sectors (58 transits) give $5.0\,\sigma_{\rm emp}$, and eight of nine sectors show a positive deficit. Sector~93 is the deepest ($2981\pm464$\,ppm, white-noise error). Without it the others give $806\pm161$\,ppm, or $3.4\,\sigma_{\rm emp}$. The significance depends on how well the rotation is removed: without pre-whitening (\texttt{bw05}) the red noise doubles and the result drops to $1.9\,\sigma_{\rm emp}$.

Transit templates from a fit to the two-minute data of Sectors 1--69 alone also recover the later dips (Figure~\ref{fig:epochs}b). We place its most probable non-grazing and grazing samples at the FFI-predicted times in Sectors 87--98 and fit only their depth. The depths are $0.86\pm0.21$ and $0.83\pm0.19$ times the earlier ones (empirical errors). If all later transits may shift together, the non-grazing model moves by $+17.5\,[+14.0,+22.0]$\,min, within the $\pm25$\,min uncertainty of the FFI timing (but see Section~\ref{sec:indep}).

\subsection{Transit Model} \label{sec:fit}

We fit the \texttt{pw\_bw03} two-minute light curve within $\pm0.35$\,d of all 248 transit epochs (227 with in-transit cadences; 112,672 cadences) with a circular, strictly periodic, quadratic limb-darkening \texttt{batman} model averaged over the two-minute exposure. We sample the posterior with \texttt{emcee}, using 40 walkers and differential-evolution, snooker and stretch moves.

The free parameters are $P$, $T_0$, $k=R_p/R_\star\in(0.003,0.3)$, the impact parameter $b\in[0,1+k)$, the total duration $T_{14}$ (which sets the circular density $\rho_\star$ in Table~\ref{tab:fit}), the limb-darkening parameters $(q_1,q_2)$ \citep{Kipping2013}, a flux offset $f_0$ and white jitter $s$. A Jacobian based on the transit geometry of \citet{Seager2003} turns the prior on $T_{14}$ into a uniform prior in $\log_{10}(\rho_\star/\mathrm{g\,cm^{-3}})\in(-2,2.5)$. Gaussian priors ($\sigma=0.1$) centre $(u_1,u_2)$ on $(0.145,0.486)$, our mean of the TESS-band coefficients of \citet{Claret2017} from PHOENIX atmospheres for $T_{\rm eff}=3200$--3300\,K and $\log g=4.5$--5.0. The error of each point is the robust scatter of its sector times a seasonal red-noise factor of 1.54--2.24, more conservative than the factors in Table~\ref{tab:detect}.

\begin{deluxetable}{lc}
\tabletypesize{\footnotesize}
\tablewidth{0pt}
\tablecaption{Transit parameters of \tic\ (conditional on non-grazing geometry, $b<1-k$) \label{tab:fit}}
\tablehead{\colhead{Parameter} & \colhead{Median and 68\% interval}}
\startdata
\multicolumn{2}{c}{\emph{Fitted parameters (SPOC 2-min, 41 sectors)}} \\
Orbital period, $P$ (d) & $3.9620626^{+0.0000097}_{-0.0000091}$ \\
Mid-transit time, $T_0$ (BJD$_{\rm TDB}$) & $2459560.94480^{+0.00232}_{-0.00212}$ \\
Radius ratio, $k=R_p/R_\star$ & $0.0335^{+0.0025}_{-0.0021}$ \\
Impact parameter, $b$ & $0.50^{+0.30}_{-0.33}$ \\
Total duration, $T_{14}$ (h) & $2.32^{+0.17}_{-0.13}$ \\
Limb darkening, $q_1$ & $0.41^{+0.18}_{-0.14}$ \\
Limb darkening, $q_2$ & $0.12^{+0.05}_{-0.06}$ \\
Flux offset, $f_0$ (ppm) & $+88^{+42}_{-41}$ \\
White jitter, $s$ (ppm) & $34^{+36}_{-24}$ \\
\hline
\multicolumn{2}{c}{\emph{Derived transit parameters}} \\
Circular density, $\rho_\star$ (\gcc) & $1.99^{+1.05}_{-1.29}$ \\
Semimajor axis, $a/R_\star$ & $11.82^{+1.80}_{-3.49}$ \\
Inclination, $i$ (deg) & $87.59^{+1.69}_{-3.03}$ \\
Full duration, $T_{23}$ (h) & $2.08^{+0.13}_{-0.17}$ \\
Model mid-transit depth (ppm) & $1225^{+134}_{-128}$ \\
$k^2$ (ppm) & $1123^{+175}_{-137}$ \\
Limb darkening, $u_1$, $u_2$ & $0.15^{+0.09}_{-0.08}$, $0.49^{+0.10}_{-0.09}$ \\
\hline
\multicolumn{2}{c}{\emph{Derived physical parameters (single non-grazing host)}} \\
$R_p$ ($\Rearth$), $R_\star=0.49\pm0.05\,\Rsun$ & $1.79^{+0.23}_{-0.21}$ \\
$R_p$ ($\Rearth$), $R_\star=0.431\pm0.013\,\Rsun$ & $1.58^{+0.13}_{-0.11}$ \\
$a$ (au) & $0.032\pm0.001$ / $0.028\pm0.004$ \\
Insolation, $S$ ($S_\oplus$) & $22\pm2$ / $30^{+12}_{-8}$ \\
$T_{\rm eq}$ ($A_B=0$, K) & $606\pm15$ / $651^{+56}_{-46}$ \\
\enddata
\tablecomments{Posteriors from the converged circular fit with prior $b<1-k$ (central 95\% intervals: $k\in[0.0294,0.0398]$, $b\in[0.03,0.92]$, $\rho_\star\in[0.20,3.81]$\,\gcc). Allowing $b>1-k$ admits a V-shaped grazing tail ($k\approx0.06$--0.24, optimized log-posterior difference $\Delta\ln p=2.6$; see text). The values of $b$, $a/R_\star$, $i$ and $\rho_\star$ mostly follow their priors. $R_p$ combines the conditional $k$ posterior with independent Gaussian $R_\star$ draws. $a$, $S$ and $T_{\rm eq}$ (zero Bond albedo, full heat redistribution) are given for 30--45\,Myr / free age and propagated via Monte Carlo from $P$, $L_\star=0.0233\pm0.0022\,\Lsun$, and $M_\star\sim\mathcal{U}(0.26,0.31)\,\Msun$ (30--45\,Myr) or a split Gaussian with $0.18^{+0.10}_{-0.07}\,\Msun$ (free age); TIC main-sequence values ($M_\star=0.426\,\Msun$, $L_\star=0.0181\,\Lsun$) give $a=0.037$\,au, $S=13\,S_\oplus$, $T_{\rm eq}=530$\,K.}
\end{deluxetable}

\paragraph{Non-grazing solution}
Our physical parameters assume a non-grazing transit ($b<1-k$). This chain converges in 14,000 steps ($>130$ autocorrelation times; Figure~\ref{fig:corner}), and Table~\ref{tab:fit} lists the posteriors. The mid-transit depth of the model exceeds the box depth because the fitted baseline lies above the robust trend and because the box averages over limb darkening and part of ingress and egress. The FFI light curve agrees: with the geometry fixed to the two-minute median, it gives $k=0.0327^{+0.0021}_{-0.0022}$.

The radius ratio is robust to the density prior, but the density is not. Because the signal only just passed the SNR cut, selection may bias $k$ high. A prior uniform in $\rho_\star$ instead of $\log\rho_\star$ moves the circular density from $1.99^{+1.05}_{-1.29}$ to $2.60^{+0.73}_{-1.06}$\,\gcc\ and its 97.5th percentile from 3.8 to 4.2\,\gcc, while $k$ changes from 0.0335 to 0.0330.

\paragraph{Grazing solutions}
With grazing geometries ($b>1-k$) allowed, the shape is weakly constrained. The chain moves between a non-grazing family ($k\approx0.034$, $b\approx0.5$) and a broad V-shaped family ($k\approx0.06$--0.24, $b\approx1.0$--1.2, $T_{14}\approx3.1$\,h) and does not converge after 40,000 steps. Direct optimization of the log posterior disfavours the best grazing solution by only $\Delta\ln p=2.6$ in all 41 sectors and 0.6 in Sectors 1--69. These differences do not measure model odds. Both families give similar ephemerides and mid-transit depths ($1251\pm142$\,ppm in this chain), but different $k$, $b$ and $\rho_\star$.

A grazing orbit is hard to reconcile with a luminous dwarf host. On a circular 3.96-d orbit the grazing family, with transits of about 3.1\,h, implies a density near 0.05\,\gcc, about 40 times lower than our free-age estimate. With the transit at apoastron, where the planet moves slowest \citep{Dawson2012}, it would need $e\gtrsim0.85$ for $\rho_\star=2.2$\,\gcc, or $e\gtrsim0.76$ for the best grazing solution ($k=0.044$, $T_{14}=2.9$\,h). The approximation degrades at such extreme $e$. An unresolved background eclipsing binary with an evolved star could also produce the long, V-shaped dip.

\paragraph{Eclipsing binary at twice the period}
A diluted pair of identical dwarfs on a circular orbit at $2P=7.924$\,d fits nearly as well as a non-grazing planet ($\Delta\chi^2=4.6$ for equal numbers of free parameters). Its equal eclipses produce neither alternating depths nor a dip at phase 0.5 when folded at $P$. In the best fit the eclipses last 3.67\,h and the pair contributes 0.33\% of the light, i.e.\ it is about 6.2\,mag fainter than the rest of the system. With the component density fixed at 5.6\,\gcc\ it is 5.6\,mag fainter. Within this model the data favour strong dilution: for component densities of 2--12\,\gcc, fixing the contribution at 10\% or 100\% raises $\chi^2$ by 12.4 or 34.1 relative to the planet, because brighter pairs need more grazing eclipses.

\subsection{Second Analysis} \label{sec:indep}

A second analysis tests whether the result depends on our pipeline. It starts again from the two-minute PDCSAP fluxes, shares no code with the first, and was written without access to our fits or this paper until its first results were saved. It was not blind: it was given the approximate period and depth, the rotation period, our stellar and limb-darkening priors, our main method, the sectors of the search, a hint at the size of the red noise and the models to compare, with a binary at 7.924\,d as a viable one. It does not filter the light curve. Every event within $\pm4$\,h gets its own quadratic baseline, fitted jointly with the transit and with seasonal harmonics of the rotation period, so no trend is interpolated under a transit. The baseline was chosen on control windows before the depth was measured. The limb-darkened light curves come from a new ring integration that agrees with \texttt{batman} to 2\,ppm, and the posterior from importance sampling.

\begin{figure}
\centering\includegraphics[width=0.94\columnwidth]{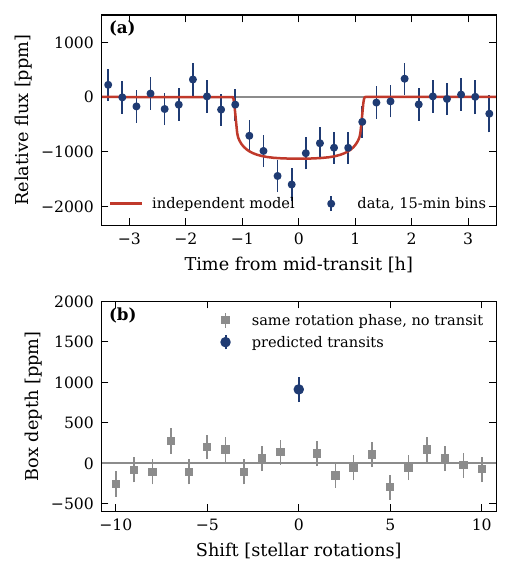}
\caption{Second analysis of the two-minute data (Section~\ref{sec:indep}). (a) The 221 events with enough data in and around the transit, after removal of the jointly fitted baselines, with the best non-grazing model of the second run for regularized limb darkening ($\Delta\chi^2=49$). (b) Depth in a 90-min box at the predicted transits (blue) and 1--10 stellar rotations earlier or later (grey). A stable spot pattern would give similar depths everywhere. Errors include the empirical noise factor of 1.48.\label{fig:indep}}
\end{figure}

The dip keeps its depth and shape (Figure~\ref{fig:indep}a). The first run, fixed in advance, gave $k=0.031^{+0.004}_{-0.003}$, but its narrow period prior ($\pm6$\,s around 3.961963\,d) excluded the period in Table~\ref{tab:fit}. We therefore quote a second run with twice the timing ranges ($\pm12$\,s in period and $\pm1$\,h in epoch). The parity, phase and starspot tests below use its timing and were made after the comparison with our fits. The second run gives $P=3.962048^{+0.000013}_{-0.000024}$\,d, $k=0.031\pm0.003$, $R_p=1.66^{+0.25}_{-0.23}\,\Rearth$ and a mid-transit depth of $1058\pm177$\,ppm, with 68\% intervals that overlap those of Table~\ref{tab:fit}. Both fits use the same photons, so this tests the method and not the signal. Odd and even transits differ by $299\pm313$\,ppm, and the depth at phase 0.5 is $198\pm155$\,ppm. The dip is on time in three of the four observing seasons. In Sectors 1--13 a shift of $+30$\,min fits slightly better than none, but only by $\Delta\chi^2=2.7$.

The recurrence is weaker in this analysis. At the original search ephemeris, a 90-min box gives $2.9\,\sigma_{\rm emp}$ in Sectors 87--98 (Table~\ref{tab:recur}). The timing matters as well. When this code fits Sectors 1--69 alone, its period predicts the later transits about an hour too early, and the box at those times gives only $1.4\,\sigma_{\rm emp}$. Resampling the events shows that Sectors 1--69 do allow an error of this size, larger than the $\pm25$\,min of Section~\ref{sec:oos}. In the later sectors the original search ephemeris stays within 6\,min of the all-sector fit in Table~\ref{tab:fit}, while the fitted FFI timing is 16--20\,min early and this one 48--61\,min. That agreement is partly luck, because over Sectors 1--69 the search ephemeris is 10--28\,min early. We give the tests at the original timing the most weight because it comes directly from the search, without any later choice. Over the methods and ephemerides we tried, the later-sector scores thus range from 1.4 to 5.0\,$\sigma_{\rm emp}$. They rest on different control sets, and none is a global false-alarm probability.

The data do not separate the competing models. A non-grazing planet, a grazing planet and a diluted binary at $2P$ improve $\chi^2$ by 50, 46 and 46 over rotation alone. The best binary here contributes 1.1\% of the light (4.9\,mag fainter). The log ratio of marginal likelihoods, non-grazing planet over binary, ranges from $-3.6$ (favours the binary) to $+1.0$ (favours the planet) with the priors on timing, density, size and dilution. The low end comes from the first run with uniform priors on density and $k$ and a logarithmic prior on the dilution, which favours faint pairs. The ratio ignores how rare such a faint, close binary is. We therefore quote no model odds.

\paragraph{Starspots}
A stable spot pattern repeats with the rotation of the star, so it should dim the star at the same rotation phase in other cycles. We see no such dimming (Figure~\ref{fig:indep}b). The box gives $910\pm157$\,ppm at the predicted transits. Of 20 boxes placed 1--10 whole rotations earlier or later, none deviates from zero by more than $1.9\sigma$, and that one is a brightening. The depth does not change significantly with rotation phase ($\chi^2$ test for a constant depth in four phase bins: $p=0.92$ with one fixed phase zero and 0.65 with phases counted from the light maximum of each sector), and it agrees between sectors of high and low spot amplitude ($856\pm216$ and $970\pm228$\,ppm). This disfavours a stable pattern at the rotation period. Evolving spots could still bias the depth.

\section{Which Star Dims?} \label{sec:where}

One TESS pixel is 21\arcsec\ wide, so the light curve blends \tic\ with its neighbours. A dip of 0.1\% could be an eclipse of one of them. Three stars, the \emph{main neighbours} below, matter most: TIC~375035134 ($T=16.3$, 18.6\arcsec\ away), TIC~375035130 ($T=17.7$, 19.5\arcsec) and TIC~375035137 ($T=12.3$, 45.5\arcsec). We test them with TESS pixels, resolved Gaia photometry and a statistical model.

\subsection{TESS Pixels} \label{sec:pix}

\begin{figure}
\centering\includegraphics[width=0.92\columnwidth]{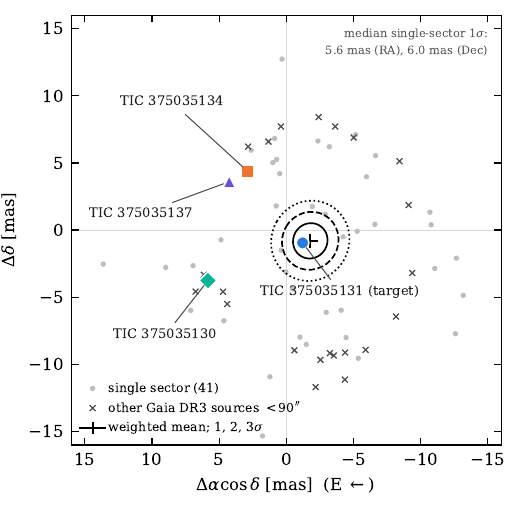}
\caption{In-transit minus out-of-transit centroid shift of \tic\ in the sky frame. Grey dots: individual sectors (median 1$\sigma$\,$\approx$\,6\,mas). Plus sign and ellipses: weighted mean with 1, 2 and 3$\sigma$ regions. Coloured markers: weighted mean shifts predicted with the TESS PRF scene model if the transit occurred on the target or on one of the three main neighbours. $\times$ symbols: the same, as unweighted means, for the other Gaia DR3 sources within 90\arcsec. East is to the left.\label{fig:centroid}}
\end{figure}

\paragraph{Centroids}
For each of the 41 two-minute sectors we measure the difference between the flux-weighted centroid in transit (central 80\%) and in a local baseline (1--3 transit durations from mid-transit). We detrend centroid and flux in the same way and calibrate the errors with the same statistic at shifted phases, scaled further by the inter-sector $\sqrt{\chi^2_{\rm red}}=1.07$. The weighted mean shift is $\Delta\alpha\cos\delta=-1.8\pm0.8$\,mas and $\Delta\delta=-0.8\pm0.9$\,mas (Figure~\ref{fig:centroid}). On its own this is a $p=0.07$ departure from zero, so the constraint comes from comparison with predictions.

We predict the shift for each candidate star from a model of the pixel scene with the TESS pixel response function \citep[PRF;][]{Bell2022}, Gaia DR3 positions propagated to each sector, and Gaia magnitudes converted to the TESS band \citep{Stassun2019}. The PDCSAP depth $D_{\rm PDC}$ corresponds to a fractional dip $D_{\rm SAP}=D_{\rm PDC}\times\texttt{CROWDSAP}$ in the aperture flux. A source $j$ that produces it moves the centroid by $\Delta c=-D_{\rm SAP}\,(c_j-c_{\rm ap})/(1-D_{\rm SAP})$, where $c_j$ and $c_{\rm ap}$ are the flux-weighted centroids of star $j$ and of the whole scene inside the aperture \citep[cf.][]{Bryson2013}. For $D_{\rm PDC}$ we use the depth in the same windows as the centroids, $1145\pm86$\,ppm (white-noise error). The apertures contain only 3--7 pixels, so $c_j$ lies much closer to $c_{\rm ap}$ than the true position of a neighbour, and the predicted shifts are only 5--7\,mas.

With the nominal PRF and the same corrected depth in every sector, the target fits and the neighbours do not. The on-target prediction gives $\chi^2=76.9$ for 82 data points, against 166.5, 165.4 and 179.9 for TIC~375035134, 375035130 and 375035137. If the depth is taken as exact, each of these $\chi^2$ values on its own corresponds to a two-sided Gaussian rejection, at 5.3$\sigma$, 5.3$\sigma$ and 5.9$\sigma$. All other modelled Gaia DR3 sources within 90\arcsec\ are rejected at $\geq5\sigma$ in the same way, and most could not produce the dip even if fully eclipsed. The depth is uncertain by 14\% when its errors are scaled to the scatter between sectors, and a constant eclipse on a neighbour would change the corrected depth between sectors, by up to a factor of 7, with the share of its light in the aperture. With one eclipse depth per star, fitted to the sector depths, and its uncertainty included, the three main neighbours are rejected at 3.4, 2.9 and 3.6$\sigma$. A joint fit of depths and centroids favours the target over them by $\Delta\chi^2=50.8$, 39.5 and 53.6. A centroid fit with a free position and the depth held fixed confines the source to within 6.3\arcsec\ of the target at nominal 99.7\% confidence.

An imperfect PRF weakens this result. In seven tests that vary the depth ($\pm25$\%), the position (by 0.07\,px) and the profile (Gaussians of $\sigma=0.6$--0.8\,px), the minimum $\Delta\chi^2$ between a neighbour and the target, for the same depth in every sector, is 44.8 (nominal 88.5). The broadest Gaussian with 75\% depth lowers it to 27.6--28.5 for TIC~375035130, which is then rejected at only 1.9--2.1$\sigma$ on its own, but this profile fits the out-of-transit centroids less well than the PRF (rms 0.069 against 0.036\,px).

\begin{figure*}[!htbp]
\centering\includegraphics[width=0.8\textwidth]{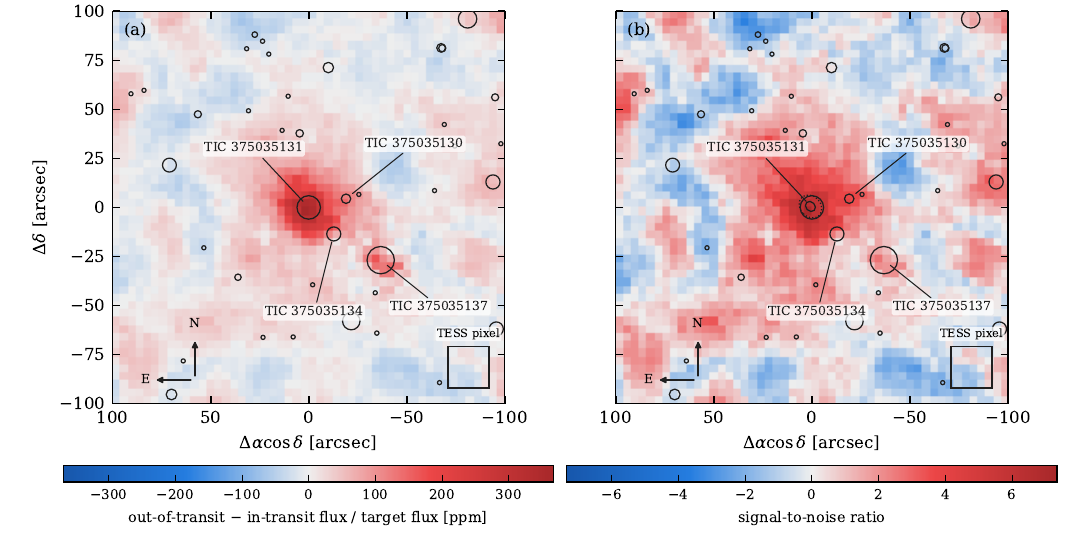}
\caption{Stacked sky-frame difference image of \tic\ from 32 TESS-SPOC FFI sectors (1--69). (a) Mean out-of-transit minus in-transit flux in 4\arcsec\ bins, in units of the total flux of the target. Each bin holds the weighted mean of the 21\arcsec\ pixels that cover it, so the bins must not be summed. (b) Signal-to-noise ratio of (a); neighbouring bins are strongly correlated. Circles: Gaia DR3 sources, sized by brightness, with the target and the three main neighbours labelled. The ellipses in (b) show the 1$\sigma$ and 3$\sigma$ position of the source from a joint PRF fit. The square shows one TESS pixel. One outlying edge pixel in one sector was masked.\label{fig:diffimg}}
\end{figure*}

\paragraph{Difference images}
As a second check we stack difference images (out-of-transit minus in-transit flux) from the 32 TESS-SPOC FFI target-pixel files of Sectors 1--69 on a common sky grid that follows the target's proper motion (Figure~\ref{fig:diffimg}). A uniform $|D/\sigma_{\rm null}|>6$ cut masks one Sector~29 edge pixel 97\arcsec\ away. The stack peaks 3\arcsec\ from the target with SNR\,=\,7.3. A joint PRF fit to the images of all sectors places the source at $(+0.75\pm1.69\arcsec,+0.50\pm1.70\arcsec)$ and disfavours the three neighbours relative to the best free position by $\Delta\chi^2=59.5$--85.2. The fit treats pixels as independent, so these values are formal and probably too high. Our own photometry of the difference images of Sectors 27--39 (Section~\ref{sec:short}) also finds the dip on the target ($1022\pm196$\,ppm, white-noise error, $3.6\,\sigma_{\rm emp}$) and none on TIC~375035137 ($52\pm115$\,ppm of its own flux).

\subsection{Gaia Epoch Photometry} \label{sec:gaia}

Gaia resolves the stars that TESS blends. Its DR4 epoch photometry covers 2014--2019 with about 64 epochs for \tic\ and each main neighbour. Two epochs fall inside predicted transits, 26 and 20\,min after mid-transit in 2016 March and 2017 March (cycles $-528$ and $-441$ of Table~\ref{tab:fit}), with a timing uncertainty of 8--9\,min from the joint posterior. They sample opposite parities.

\begin{figure}
\centering\includegraphics[width=0.94\columnwidth]{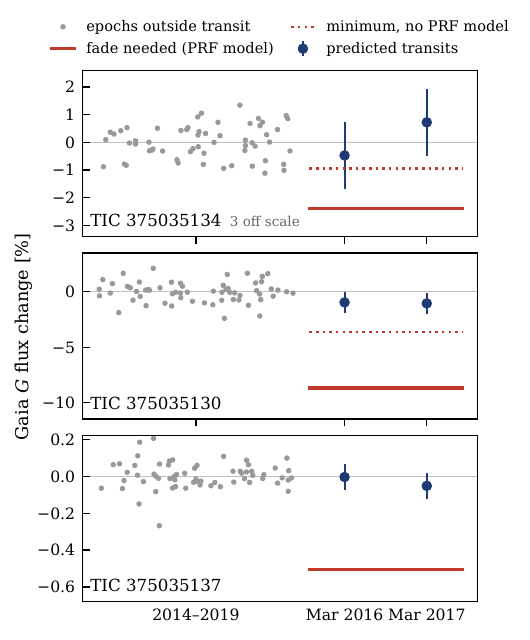}
\caption{Gaia DR4 $G$ photometry of the three main neighbours at two predicted transits (blue; error bars show the standard deviation of the grey points). Grey: 61--62 epochs of 2014--2019 more than 2\,h from a predicted transit, spread horizontally for clarity. Three lie off scale in the top panel. Red lines: the fade each star would need to cause the TESS dip, from the PRF scene model (solid) and as a lower limit with all its light in the aperture (dotted; 0.03\% for TIC~375035137, not drawn).\label{fig:gaia}}
\end{figure}

In the PRF scene model, a neighbour that causes the dip must fade by far more than 0.1\%. We divide the 1091-ppm depth by the mean over all sectors of the star's share of the aperture flux in the PRF scene model divided by \texttt{CROWDSAP}. The fade is smallest if all light of the neighbour falls inside the aperture. This lower limit, given in parentheses, needs no PRF model for the neighbour. TIC~375035130 must fade by 8.7\% (at least 3.7\%) but changes by $-1.0$ and $-1.1$\%, with a scatter of 0.9\% among its epochs more than 2\,h from a predicted transit. TIC~375035137 must fade by 0.51\% (at least 0.03\%) but changes by 0.00 and $-0.05$\%, with a scatter of 0.07\%. TIC~375035134 must fade by 2.4\% (at least 0.9\%) and changes by $-0.5$ and $+0.7$\%, with a scatter of 1.2\% (Figure~\ref{fig:gaia}).

Two of the three neighbours fail this test. If eclipses are equally deep in both bands and flat-bottomed, the measurements disagree with the required fade at 6.5$\sigma$ for TIC~375035130, 6.2$\sigma$ for 375035137 and 2.8$\sigma$ for 375035134. These values assume Gaussian scatter and include the TESS depth error. V-shaped eclipses, or eclipses in only one parity, must be deeper to leave the same TESS dip, which gives 6.6--7.6$\sigma$, 6.4--7.4$\sigma$ and 2.9--3.3$\sigma$ at the nominal times. Mid-transits $1\sigma$ earlier lower the V-shaped values to 6.2, 5.9 and 2.6$\sigma$. Eclipses half as deep in $G$ as in the TESS band would lower the three values to 4.1, 3.9 and 1.5$\sigma$. The lower-limit fade of TIC~375035130 is disfavoured at 3.4$\sigma$ for equal depths but at only 1.2$\sigma$ for half the depth in $G$. The limit for TIC~375035137 sets no constraint, so that case rests on the PRF model. One of its two epochs has an unusual processing flag, but the other alone gives 5.4$\sigma$. The TESS difference images independently show no dip on this star (Section~\ref{sec:pix}).

Gaia therefore supports the pixel tests against TIC~375035130 and 375035137 with independent observations, and leaves the case against TIC~375035134 mainly to the pixels. DR4 classifies all three as not variable. The target itself offers no test. During the 2016 transit it flared by 38\% in $G$. During the 2017 transit $G$ is 0.2\% high with a scatter of 0.7\%, and BP is 3.8\% low with a scatter of 2.3\% (2 of 59 other epochs are as faint). Neither epoch can show a 0.1\% dip. A much bluer hidden binary would dim more in BP, but one deficit of $1.6\sigma$ is no evidence for it.

\subsection{False-Positive Probability} \label{sec:fpp}

TRICERATOPS \citep{Giacalone2020,Giacalone2021} compares how well planets and eclipsing binaries, on the target or on nearby and unresolved stars, explain a transit light curve. We run it on the folded two-minute light curve in 10-min bins, with the SPOC apertures of Sectors 13, 39, 69 and 96 and $10^6$ draws per scenario (Table~\ref{tab:fpp}). It returns a false-positive probability (FPP) and the part of it due to nearby stars (NFPP). All of the NFPP comes from catalogued stars at least 18\arcsec\ away. TRICERATOPS does not use the evidence against them from the centroids, difference images and Gaia. The conditional FPP in Table~\ref{tab:fpp} removes these scenarios and renormalizes, keeping unresolved companions and background blends. For TIC parameters it is 2--5\%, mostly from a planet orbiting a bound companion.

\begin{deluxetable}{lccc}
\tabletypesize{\footnotesize}
\tablewidth{0pt}
\tablecaption{TRICERATOPS sensitivity tests (\%) \label{tab:fpp}}
\tablehead{\colhead{Star} & \colhead{FPP} & \colhead{NFPP} & \colhead{Cond.\ FPP}}
\startdata
TIC, white noise & $25\pm3$ & $22\pm2$ & $3.6\pm1.0$ \\
TIC & $48\pm1$ & $45\pm1$ & $4.4\pm0.5$ \\
Young, $0.275\,\Msun$ & $7.5\pm0.2$ & $7.3\pm0.2$ & $0.15\pm0.01$ \\
Young, $0.18\,\Msun$ & $6.2\pm0.1$ & $6.1\pm0.1$ & $0.10\pm0.01$ \\
\enddata
\tablecomments{Errors are seed-to-seed scatter. The first row uses the 0.5-d biweight light curve (white bin error 273\,ppm) and ten seeds. The others use the primary \texttt{pw\_bw03} light curve with red-noise-inflated bin errors (455\,ppm) and five seeds. The young-star rows adopt $R_\star=0.49\,\Rsun$ and $T_{\rm eff}=3220$\,K.}
\end{deluxetable}

No run validates the candidate. \citet{Giacalone2021} require both FPP\,$<$\,1.5\% and NFPP\,$<$\,0.1\%. With TIC parameters the raw NFPP falls in their \emph{likely nearby false positive} category (NFPP $>10$\%), in tension with the localization tests, and the conditional FPP exceeds 1.5\%. They also find the FPP alone unreliable for signals with SNR below 15. That limit does not transfer directly to our SNR of about 8.2, which uses the crowding-corrected depth and the SPOC 2-h precision. They use the uncorrected depth and another noise estimate.

The choice of stellar parameters changes the result strongly. With the TIC density of 7.5\,\gcc, a central transit on a circular orbit would last only 1.7\,h, shorter than observed, which penalizes a planet on the target. With young-star parameters the conditional FPP would pass the 1.5\% limit. This is not validation: conditioning sets the NFPP to zero by construction, the raw NFPP is still 6--7\%, and the field-star binary priors do not suit an over-luminous young star. With the average DR4 detection limits of Section~\ref{sec:star} as a contrast curve, the conditional FPP falls to $1.4\pm0.2$\% (TIC) and 0.04--0.05\% (young star), but the raw FPP (50\% and 7--8\%) does not improve.

\section{The 1.261-Day Dip} \label{sec:short}

The second BLS peak of \tic\ misses both survey thresholds (Section~\ref{sec:search}), but it recurs and could be a second planet or distort the main dip. At its original timing and duration, the nine later sectors give $345\pm106$\,ppm (white-noise error) with the unmasked filter of Section~\ref{sec:oos}, after we remove points within 0.07\,d of the main events predicted by the all-sector fit. Of 20,000 restricted random ephemerides at 1.05--1.60\,d, 14 reach this depth (28 and 25 with two other filters). It does not drive the main signal: removing points within 0.04\,d of the weaker events changes the 3.96-d depth from $742\pm155$ to $679\pm160$\,ppm.

\begin{deluxetable}{lrrrr}
\tabletypesize{\footnotesize}
\tablewidth{0pt}
\tablecaption{Depth of the 1.261-d dip in shared sectors (ppm)\label{tab:short}}
\tablehead{\colhead{Interval} & \colhead{Sectors} & \colhead{SPOC} & \colhead{FFI} & \colhead{QLP}}
\startdata
S1--13 & 12 & $757\pm103$ & $849\pm147$ & $427\pm162$ \\
S27--39 & 11 & $467\pm110$ & $528\pm145$ & $-243\pm156$ \\
S62--69 & 8 & $596\pm126$ & $667\pm144$ & $482\pm180$ \\
S87--98 & 8 & $483\pm119$ & \nodata & $518\pm144$ \\
\hline
S1--69 & 31 & $615\pm64$ & $680\pm84$ & $193\pm95$ \\
All & 39 & $585\pm57$ & \nodata & $292\pm79$ \\
\enddata
\tablecomments{SPOC: two-minute data. FFI: TESS-SPOC light curves. Errors assume white noise. Over S1--69 the sector-to-sector scatter exceeds them by factors of 1.7, 1.3 and 1.4, respectively. All reductions use the same 0.5-d biweight filter and box and mask both signals. Sectors 3 and 94 lack matching QLP data.}
\end{deluxetable}

The reductions disagree about it in one season. With the same 0.5-d biweight and no pre-whitening (Table~\ref{tab:short}), QLP gives $-243\pm156$\,ppm in Sectors 27--39, and only 3 of 11 sectors are positive. TESS-SPOC light curves from the same 10-min images give $528\pm145$\,ppm, so cadence is not the cause. In matched 10-min bins the two-minute depth exceeds the QLP depth by 692\,ppm with rotation pre-whitening, 4.3 standard deviations above the mean of 160 shifted phases, and by 697\,ppm with the biweight alone, only 1.7 standard deviations. We selected this season for further tests after we saw the discrepancy.

The image calibration does not explain the gap, and the role of the aperture is unclear. In Sectors 27--39 QLP used images from the TESS Image CAlibrator \citep[TICA;][]{Fausnaugh2020,Kunimoto2021} and, for \tic, a 2.5-px aperture that includes most of the light of TIC~375035137, 2.2\,px away. In our own photometry of difference images (aperture sums and a joint PRF fit of both stars), the SPOC and TICA calibrations change the depth by at most 59\,ppm. Smaller apertures tend to give larger depths, but the difference lies 2.3 standard deviations above the control mean in QLP (1.75 against 2.5\,px) and only 0.9 in ours (1.0 against 2.5\,px). The stronger 3.962-d dip remains visible in the 2.5-px QLP aperture ($747\pm224$\,ppm). Noise in the light of TIC~375035137 or the QLP processing could contribute.

The pixels do not settle its origin. In the centroid test of Section~\ref{sec:pix} the target gives $\chi^2=58.4$ for 82 data points at 1.261\,d, against 100.1--112.1 for the three neighbours, which are not firmly rejected on their own ($p=0.015$--0.085). With the shallower QLP depth of 292\,ppm, the differences $\Delta\chi^2$ drop from 42--54 to 10--16. A zero shift, as expected from a processing artefact, fits as well as the target ($\chi^2=60.4$). We leave the origin of the 1.261-d dip open and do not interpret it as a second planet.

\section{Discussion} \label{sec:discussion}

\subsection{What Remains Possible} \label{sec:remains}

The data argue against four explanations. The first two would mean that the dip is not real. (i)~An artefact of one reduction or one code is unlikely, because the dip appears with consistent depths in three reductions and in two analyses that share no code. All of them use the same TESS photons, so they do not exclude a systematic error that they share. (ii)~A fluctuation confined to the discovery data is unlikely, because the original ephemeris predicts dips in later observations that share no photons with the search. This evidence is moderate: at the original ephemeris the dip stands 2.9--4.2 standard deviations above its controls, depending on filter and code, and refitted timings give 1.4--5.0\,$\sigma_{\rm emp}$.

The other two would give the dip another source. (iii)~A stable spot pattern is unlikely, because the dip does not recur at the same rotation phase away from the predicted transits (Section~\ref{sec:indep}), the period is not close to a low-order multiple of the rotation period ($P/P_{\rm rot}=4.269$), and the transit lasts about one tenth of a rotation. (iv)~An eclipsing binary on a star that Gaia resolves is disfavoured by the centroids for every modelled source between 18\arcsec\ and 90\arcsec, by the difference images for the three main neighbours, and by Gaia photometry for two of them.

The data do not exclude an eclipsing binary, or a transiting planet around another star, that lies within a few arcseconds of the target and is unresolved by Gaia. Such a source could be bound or a chance alignment. Our best binary fits need a source 5--6\,mag fainter than \tic\ (Sections~\ref{sec:fit} and \ref{sec:indep}), below the average Gaia DR4 detection limits (Section~\ref{sec:star}) unless the pair is much bluer than \tic. This is the main alternative to a planet around \tic, and TESS photometry alone cannot rule it out. Unequal alternating eclipses are not excluded either: the odd/even error is $\pm289$\,ppm, and the Gaussian process that we discarded gives a contrast of $2.6\,\sigma_{\rm emp}$.

\paragraph{Density and eccentricity}
The transit density assumes a circular orbit. The posterior of $b$ follows its prior, so the median density reflects the priors, and the data set only an upper limit (3.8\,\gcc\ at 97.5\%, or 4.2\,\gcc\ for a uniform density prior). Our estimates of $2.2$--$3.7$\,\gcc\ stay below it, although 3.1--3.7\,\gcc\ needs a fairly central transit ($b\lesssim0.4$). The duration gives the direct test. A circular transit of the 30- and 45-Myr track stars (3.9 and 5.3\,\gcc) lasts at most 2.12 and 1.91\,h, about 1.6 and 3 times the lower error of $T_{14}=2.32$\,h too short. For a main-sequence star as luminous as \tic\ ($7.5\pm0.8$\,\gcc) the maximum is 1.70\,h.

Moderate eccentricity can lengthen a transit \citep{Dawson2012}. With the transit at apoastron, even the upper limit requires $e\gtrsim0.22$ for the TIC density, 0.18 for the 60-Myr model (6.5\,\gcc) and 0.13 for one star of an equal-mass pair (5.6\,\gcc). A larger, cooler star would also ease the tension, and magnetic models of young M dwarfs point in that direction \citep{Feiden2016}.

\subsection{If It Is a Planet} \label{sec:planet}

A non-grazing transit around a single young host would make the candidate a $1.79^{+0.23}_{-0.21}\,\Rearth$ planet with an insolation of $S\approx22$--$30\,S_\oplus$ and an equilibrium temperature of $T_{\rm eq}\approx606$--651\,K (Table~\ref{tab:fit}). Scaling to the model radii at 30--45\,Myr gives 1.59--1.66\,$\Rearth$. Either value is close to estimates of the radius valley for low-mass stars \citep{Cloutier2020}. With confirmed membership in the 30--45\,Myr complex, it would join the few transiting candidates below 2\,$\Rearth$ younger than a few hundred Myr \citep[cf.][]{Hedges2021,Newton2021,Capistrant2024} and would have a young mid-M host.

Two effects could change even a confirmed planet's radius. Unocculted starspots raise the apparent $R_p/R_\star$ \citep{Rackham2018}: if spots reduce the out-of-transit flux by 10--24\% while the transit chord stays unspotted, the bias is about 5--15\%. An unresolved bound star would dilute the dip, so the true $R_p/R_\star$ would be larger, while each star would be smaller than our combined-light radius. For identical twins and a fixed transit geometry the two changes cancel.

\subsection{How to Settle It} \label{sec:followup}

\paragraph{High-resolution imaging}
Speckle imaging, for example with Zorro at Gemini-South \citep{Scott2021}, would search for companions within $\sim$0\farcs02--1\farcs2 and provide a contrast curve for this star. It is the first test of the diluted-binary scenario, although a pair 5--6\,mag fainter may lie beyond its reach, especially at small separations.

\paragraph{Spectroscopy}
Velocities with errors well below 1\,km\,s$^{-1}$ at several epochs would test membership (Table~\ref{tab:star}) and reveal close binaries. Higher resolution would also tighten the lithium limit. \citet{Wood2023} placed the lithium-depletion boundary of Carina at $M_K\approx6.8$. A single Carina member with $M_{K_s}=6.09$ should already have lost its lithium, consistent with the SDSS spectrum, whereas each star of an equal-flux binary would have $M_{K_s}\approx6.84$, near the boundary.

\paragraph{Transit photometry in several bands}
Resolved photometry would show directly which star dims, and a depth that is the same from the optical to the near-infrared would argue against a blend with a star of another colour. A background binary of similar colour would pass this test. SPECULOOS-South \citep{Delrez2018,Sebastian2021} or the multi-band imager \href{https://lco.global/documents/2439/MuSCAT4_Release_Notes_20240129.pdf}{MuSCAT4} on the 2-m Faulkes Telescope South could attempt this. For a depth of 0.1\%, several transits may have to be combined. With the ephemeris of Table~\ref{tab:fit}, the standard deviation of the mid-transit time stays at 8--9\,min throughout 2027. The grazing solutions of the unconverged chain are less certain (12--14\,min) and place the events 7--9\,min earlier. The second fit of Section~\ref{sec:indep} places the January~13 event 8\,min earlier, with a 68\% range of 22\,min early to 1\,min late.

Table~\ref{tab:windows} lists four runs in early 2027. Two ground-based events are unlikely to improve on the odd/even uncertainty from TESS ($\pm289$\,ppm), so their main value is to localize the dip at arcsecond scale. January~13 leaves little time after egress. January~21 has a longer baseline but a nearly full Moon. On January~17 (14:43 UTC) the predicted 1.261-d dip nominally falls only 8\,min from the main event, although its timing is uncertain, so we do not recommend that date. The March events are consecutive and sample opposite parities.

\begin{deluxetable}{lccc}
\tabletypesize{\footnotesize}
\tablewidth{0pt}
\tablecaption{Observing runs for \tic\ in early 2027 (UTC) \label{tab:windows}}
\tablehead{\colhead{Date, site} & \colhead{Mid-transit} & \colhead{Run} & \colhead{After egress\tablenotemark{a}}}
\startdata
Jan 13, Siding Spring & 15:37 & 12:30--17:30 & 43 / 3\,min \\
Jan 21, Siding Spring & 13:48 & 10:48--16:48 & 110 / 70\,min \\
Mar 6, Cerro Tololo & 03:47 & 00:45--05:45 & 48 / 8\,min \\
Mar 10, Cerro Tololo & 02:52 & 00:35--05:35 & 93 / 53\,min \\
\enddata
\tablenotetext{a}{Baseline left after a 2.32-h transit / a 3.67-h eclipse centred at the nominal time.}
\tablecomments{The target stays above $30\degr$ and the Sun below $-18\degr$ in all runs. The Moon is below the horizon except on January~21.}
\end{deluxetable}

\paragraph{Future space photometry}
The \texttt{tess-point} tables list no further TESS sector for \tic\ through Sector~134. The star also lies in LOPS2, the first long-pointing field of the PLATO mission \citep{Nascimbeni2025}, which does not guarantee a light curve.

\section{Conclusion and Outlook} \label{sec:summary}

TESS photometry makes a good case that a dip of about 0.1\% repeats every 3.962\,d near \tic. The dip survives a change of reduction and of modelling code, and in a retrospective test the original search ephemeris predicts it in nine sectors that the search never used. The weakest part of this case is the strength of the recurrence (2.9--4.2 control standard deviations at the original timing, 1.4--5.0 with refitted ones). Among the stars that Gaia resolves, \tic\ is the best match to the TESS pixels, and Gaia photometry speaks against two of its three main neighbours.

The nature of the source remains open. A small planet around \tic\ and a faint eclipsing binary hidden in its light predict nearly the same TESS light curve, so new reductions are unlikely to separate them. Their other predictions differ. Our best binary fits require a second source 5--6\,mag fainter within a few arcseconds, and a difference in colour would usually make the depth change with wavelength. We do not validate the candidate statistically. High-resolution imaging and multi-band transits would carry more weight than further TESS analysis.

If \tic\ is a single member of the 30--45\,Myr Carina complex, a confirmed planet of 1.6--1.8\,$\Rearth$ would lie close to the radius valley of low-mass stars at an age when mass loss may still be under way. On a circular orbit the transit lasts longer than self-consistent models of that age allow, by about 1.6--3 times the lower error of the duration, which a larger, cooler star or a modest eccentricity could explain. If the star is an unresolved pair, as its height above the main sequence and one spectroscopic gravity allow, the host of the planet would be ambiguous and its radius could change.

Two lessons may help similar searches. For this star, which rotates in less than a day, removing the rotation before the transit filter matters: with the same 0.5-d filter, it raises the dip in the later sectors from 1.9 to $4.7\,\sigma_{\rm emp}$. Peaks near the thresholds need care, because a third peak of similar strength did not recur.

\begin{acknowledgments}
\small
We thank UniverseTBD for its AstroPop event on the use of AI in astronomy.

This paper includes data collected by the TESS mission, which are publicly available from the Mikulski Archive for Space Telescopes (MAST) at the Space Telescope Science Institute (STScI). Funding for the TESS mission is provided by NASA's Science Mission Directorate. STScI is operated by the Association of Universities for Research in Astronomy, Inc., under NASA contract NAS5--26555. We used the SPOC two-minute light curves (\dataset[doi:10.17909/t9-nmc8-f686]{https://doi.org/10.17909/t9-nmc8-f686}) and the TESS-SPOC (\dataset[doi:10.17909/t9-wpz1-8s54]{https://doi.org/10.17909/t9-wpz1-8s54}) and QLP (\dataset[doi:10.17909/t9-r086-e880]{https://doi.org/10.17909/t9-r086-e880}) high-level science products. We thank the TESS Science Processing Operations Center and the QLP team at the TESS Science Office at MIT for these data products.

The two-minute data of \tic\ were obtained through TESS Guest Investigator programmes G011180 (PI Dressing), G03202 (PI Paudel), G03052 (PI Doyle), G05105 (PI Davenport), G05106 and G07089 (PI Gillen), G07036 (PI Wainer), G08046 (PI Battley), G08158 (PI Rapetti) and G08137 (PI Feinstein). We are grateful to these teams for proposing the target.

This work has made use of data from the European Space Agency (ESA) mission Gaia (\url{https://www.cosmos.esa.int/gaia}), processed by the Gaia Data Processing and Analysis Consortium (DPAC, \url{https://www.cosmos.esa.int/web/gaia/dpac/consortium}). Funding for the DPAC has been provided by national institutions, in particular the institutions participating in the Gaia Multilateral Agreement. This publication makes use of data products from the Two Micron All Sky Survey, which is a joint project of the University of Massachusetts and the Infrared Processing and Analysis Center/California Institute of Technology, funded by NASA and the National Science Foundation.

This research has made use of the Exoplanet Follow-up Observation Program (ExoFOP; \dataset[doi:10.26134/ExoFOP5]{https://doi.org/10.26134/ExoFOP5}) website and the NASA Exoplanet Archive planetary systems table (\dataset[doi:10.26133/NEA12]{https://doi.org/10.26133/NEA12}), which are operated by the California Institute of Technology under contract with NASA under the Exoplanet Exploration Program. This research has made use of the SIMBAD database and the VizieR catalogue access tool, operated at CDS, Strasbourg, France \citep{Wenger2000,Ochsenbein2000}, and of NASA's Astrophysics Data System.

Funding for the Sloan Digital Sky Survey V has been provided by the Alfred P. Sloan Foundation, the Heising-Simons Foundation, the National Science Foundation, and the Participating Institutions. SDSS acknowledges support and resources from the Center for High-Performance Computing at the University of Utah. SDSS telescopes are located at Apache Point Observatory, funded by the Astrophysical Research Consortium and operated by New Mexico State University, and at Las Campanas Observatory, operated by the Carnegie Institution for Science. The SDSS web site is \url{https://www.sdss.org}. SDSS is managed by the Astrophysical Research Consortium for the Participating Institutions of the SDSS Collaboration, including the Carnegie Institution for Science, Chilean National Time Allocation Committee (CNTAC) ratified researchers, Caltech, the Gotham Participation Group, Harvard University, Heidelberg University, The Flatiron Institute, The Johns Hopkins University, L'Ecole polytechnique f\'{e}d\'{e}rale de Lausanne (EPFL), Leibniz-Institut f\"{u}r Astrophysik Potsdam (AIP), Max-Planck-Institut f\"{u}r Astronomie (MPIA Heidelberg), Max-Planck-Institut f\"{u}r Extraterrestrische Physik (MPE), Nanjing University, National Astronomical Observatories of China (NAOC), New Mexico State University, The Ohio State University, Pennsylvania State University, Smithsonian Astrophysical Observatory, Space Telescope Science Institute (STScI), the Stellar Astrophysics Participation Group, Universidad Nacional Aut\'{o}noma de M\'{e}xico, University of Arizona, University of Colorado Boulder, University of Illinois at Urbana-Champaign, University of Toronto, University of Utah, University of Virginia, Yale University, and Yunnan University.

\emph{Use of AI tools.} The data analysis, code and text were produced with the AI assistants Claude (Anthropic), Codex/GPT (OpenAI) and Gemini (Google) under the author's direction. Codex/GPT wrote the second analysis with the prior information described in Section~\ref{sec:indep}. The author takes full responsibility for the work. No AI system is an author.
\end{acknowledgments}

\facilities{TESS, Gaia, Du Pont (BOSS), MAST, Exoplanet Archive}

\software{astropy \citep{Astropy2013,Astropy2018,Astropy2022}, astropy-healpix, astroquery \citep{Ginsburg2019}, banyan\_sigma \citep{Gagne2018,Gagne2026}, batman \citep{Kreidberg2015}, celerite2 \citep{ForemanMackey2017,ForemanMackey2018}, corner \citep{ForemanMackey2016}, emcee \citep{ForemanMackey2013}, lightkurve \citep{Lightkurve2018}, matplotlib \citep{Hunter2007}, numba \citep{Lam2015}, numpy \citep{Harris2020}, pandas \citep{McKinney2010,Pandas2026}, scipy \citep{Virtanen2020}, tess-point \citep{Burke2020}, TESS\_PRF \citep{Bell2022}, TRICERATOPS \citep{Giacalone2020,Giacalone2021}, wotan \citep{Hippke2019}.}

\section*{Data availability}
The TESS and Gaia data are available from MAST and the ESA Gaia Archive, and the spectrum from \href{https://www.sdss.org/dr20/}{SDSS DR20}. Our own apertures use the \dataset[SPOC]{https://doi.org/10.17909/0cp4-2j79} and \dataset[TICA]{https://doi.org/10.17909/t9-9j8c-7d30} full-frame images, and we used the \dataset[LOPS2 maps]{https://zenodo.org/records/14720127}. The analysis code, detrended light curves of \tic, posterior samples and derived tables are in the \href{https://github.com/BranislavMateas/tic375035131-candidate}{project repository}. This is version 2.0. All versions are archived at \dataset[doi:10.5281/zenodo.25176942]{https://doi.org/10.5281/zenodo.25176942}. The repository also holds notes on the two other signals of Section~\ref{sec:search} and checks of survey photometry that cannot test a 0.1\% dip.

\appendix

\section{Posterior of the Transit Fit} \label{sec:corner}

\begin{figure}[!htbp]
\centering\includegraphics[width=0.62\textwidth]{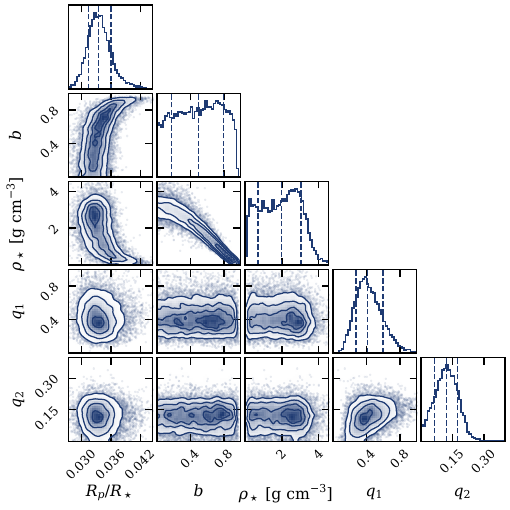}
\caption{Marginal posteriors of four of the nine fitted parameters, and of the circular density, in the non-grazing SPOC two-minute fit to \tic\ ($b<1-k$, Section~\ref{sec:fit}). Dashed lines mark the 16th, 50th and 84th percentiles.\label{fig:corner}}
\end{figure}

Figure~\ref{fig:corner} shows the posterior distributions of the non-grazing fit in Table~\ref{tab:fit}. The impact parameter and the density are strongly anticorrelated, because a more central transit needs a denser star to last equally long.

\bibliography{refs}{}
\bibliographystyle{aasjournalv7}

\end{document}